\documentclass[11pt]{article}
\usepackage{geometry}
\usepackage{amsmath}
\usepackage{amssymb}
\usepackage{amsthm}
\usepackage{mathtools}
\usepackage{bm}

\usepackage{graphicx}
\usepackage{booktabs}
\usepackage{multirow}
\usepackage{subcaption}
\usepackage{algorithm}
\usepackage{algpseudocode}

\usepackage{enumitem}
\usepackage{xcolor}

\usepackage[
  backend=bibtex,
  style=numeric,
  sorting=none
]{biblatex}
\usepackage[
  colorlinks=true,
  linkcolor=blue,
  citecolor=blue,
  urlcolor=blue
]{hyperref}
\usepackage[nameinlink,noabbrev]{cleveref}

\makeatletter
\providecommand{\theHALG@line}{}
\renewcommand{\theHALG@line}{\thealgorithm.\arabic{ALG@line}}
\makeatother

\newtheorem{theorem}{Theorem}[section]
\newtheorem{lemma}[theorem]{Lemma}
\newtheorem{proposition}[theorem]{Proposition}

\theoremstyle{definition}

\theoremstyle{remark}
\newtheorem{remark}[theorem]{Remark}

\newcommand{\vect}[1]{\bm{#1}}

\DeclareMathOperator{\diag}{diag}

\newcommand{\eps}{\varepsilon}

\newif\ifshowcomments
\showcommentsfalse

\ifshowcomments
  \newcommand{\todo}[1]{\textcolor{red}{[TODO: #1]}}
  \newcommand{\zyj}[1]{\textcolor{blue}{[ZYJ: #1]}}
  \newcommand{\qmy}[1]{\textcolor{teal}{[QMY: #1]}}
  \newcommand{\advisor}[1]{\textcolor{violet}{[Advisor: #1]}}
\else
  \newcommand{\todo}[1]{}
  \newcommand{\zyj}[1]{}
  \newcommand{\qmy}[1]{}
  \newcommand{\advisor}[1]{}
\fi

\title{Low-Cost Perturbative Energy Correction for Incompletely Converged
Configuration Interaction Wave Functions}
\author{%
  \normalsize
  Mingyu Qiu\textsuperscript{1}\thanks{Mingyu Qiu and Yuejia Zhang contributed equally to this work.}%
  \enspace Yuejia Zhang\textsuperscript{2}\footnotemark[1]%
  \enspace Zhenlin Zhang\textsuperscript{1}%
  \enspace Zhiyuan Zhang\textsuperscript{1}%
  \enspace Yingzhou Li\textsuperscript{2,3,4}\thanks{%
    Corresponding authors are Yingzhou Li
    (\href{mailto:yingzhouli@fudan.edu.cn}{yingzhouli@fudan.edu.cn})
    and Wei Hu
    (\href{mailto:whuustc@ustc.edu.cn}{whuustc@ustc.edu.cn}).}%
  \enspace Wei Hu\textsuperscript{1}\footnotemark[2]\\[0.7em]
  {\small\parbox{0.92\textwidth}{\centering
    \textsuperscript{1}School of Future Technology, Hefei National Research
    Center for Physical Sciences at the Microscale, and Hefei National
    Laboratory, University of Science and Technology of China,
    Hefei, Anhui 230026, China\\[0.2em]
    \textsuperscript{2}School of Mathematical Sciences, Fudan University,
    Shanghai 200433, China\\[0.2em]
    \textsuperscript{3}Shanghai Key Laboratory for Contemporary Applied
    Mathematics, Fudan University, Shanghai 200433, China\\[0.2em]
    \textsuperscript{4}Key Laboratory of Computational Physical Sciences,
    Ministry of Education, Fudan University, Shanghai 200433, China%
  }}%
}
\date{}

\begin{document}

\maketitle

\begin{abstract}
Accurate configuration interaction (CI) energies can be obtained
before the CI coefficients are fully converged.
We develop an energy post-processing method based on the projected
diagonal Olsen correction to recover the energy missed by incomplete
coefficient convergence within a selected determinant space.
Given the current CI vector, its residual, and the Hamiltonian
diagonal, the scalar correction is evaluated in one pass without an
additional Hamiltonian application.
For nearly diagonal Hamiltonians and an input wave-function error
of $O(\varepsilon)$, the correction cancels the leading second-order
energy error and gives an $O(\varepsilon^3)$ estimate.
Third-order accuracy is optimal given these inputs.
The same correction yields a trial state whose Rayleigh quotient is
variational and has $O(\varepsilon^4)$ error in this regime.
Evaluating that quotient requires one additional Hamiltonian application.
A local spectral analysis explains why the scalar estimate can
overcorrect the energy for a fixed Hamiltonian.
In adaptive sampling CI, the scalar correction reaches selected
energy tolerances one to three Davidson iterations earlier.
In projector CI for H$_2$O, one corrected trial state recovers
$93.4\%$ of the energy lowering obtained by post-diagonalization
at less than one-fifth of the cost.
For the Cr$_2$/Ahlrichs benchmark, adding the internal correction to
iterative perturbative coordinate descent FCI reduces the time to
reach the same energy target from $3.10$ to $1.87$~h.
\end{abstract}

\section{Introduction}
\label{sec:introduction}

Accurate energies are often the primary objective of large-scale
configuration interaction (CI) calculations.
A selected CI calculation alternates between identifying important
determinants and optimizing their coefficients in the resulting space
\cite{Huron1973,SchriberEvangelista2016}.
Even after a useful determinant space has been selected, converging
the coefficients can require many iterations.
The energy attainable in the current space and the energy reported
by the current iterate can therefore differ substantially.

Selected CI is one of several approaches to the FCI problem
\cite{Eriksen2021}. Other approaches include the density matrix
renormalization group~\cite{White1992,WhiteMartin1999,ChanSharma2011}
and projector Monte Carlo methods such as FCI quantum Monte
Carlo~\cite{Booth2009,Cleland2010,Petruzielo2012}.

For a current determinant space $\mathcal V$, let $E_{\mathcal V}$ be its
lowest Ritz energy, $E_0$ the Rayleigh quotient of the current iterate,
and $E_{\rm FCI}$ the full CI ground-state energy in the same orbital basis.
The energy error decomposes as
\[
E_0-E_{\rm FCI}
=
\underbrace{E_0-E_{\mathcal V}}_{\text{incomplete coefficient convergence}}
+
\underbrace{E_{\mathcal V}-E_{\rm FCI}}_{\text{determinant-space truncation}}.
\]
External second-order perturbation theory (PT2) estimates the truncation
contribution after variational optimization in selected CI, including
modern implementations of CIPSI, heat-bath CI, and iCI with selection
\cite{Huron1973,Garniron2019QP,Holmes2016,Sharma2017,Li2018FastSHCI,ZhangLiuHoffmann2020}.
Related treatments of external correlation are also widely used in
multireference perturbation theory~\cite{Roos1982,Andersson1990}.
Iterative perturbative coordinate descent FCI (IP-CDFCI) maintains an
external-space perturbative estimate during coordinate updates
~\cite{PCDFCI2026}. The internal contribution can remain appreciable
even after the external correction has been applied.

Perturbative wave-function corrections have long been used to construct
expansion subspaces for iterative diagonalization~\cite{BartlettBrandas1972,WindomBartlett2023,Roh2025}.
Davidson diagonalization is widely used to solve the CI eigenvalue
problem within a fixed determinant space~\cite{Davidson1975}.
Modern preconditioned eigensolver libraries support this use of
correction directions~\cite{StathopoulosMcCombs2010}.
Olsen, J{\o}rgensen, and Simons~\cite{Olsen1990} introduced a projected
diagonal correction equation to generate an update direction in an
iterative FCI eigensolver.
We use the same equation to extract an energy correction from the
residual of an unfinished CI iterate.
The correction is evaluated as post-processing along the original
solver trajectory.
This gives two ways to use the same correction: a scalar estimate
from data already available at the current iterate, and a corrected
trial state whose Rayleigh quotient can be evaluated with one further
Hamiltonian application.

The scalar estimate can be computed without forming the correction
vector. Given an admissible pivot, a single pass over the combined
support of the CI vector and its residual evaluates the required
sums in $O(n_{\cup})$ operations using $O(1)$ auxiliary storage.
Pivot elimination and a Sherman--Morrison update handle a diagonal
entry approaching or coinciding with $E_0$ under the projected
positivity condition.

For nearly diagonal Hamiltonians, following Notay's perturbative
framework~\cite{Notay2004}, we show that the scalar correction cancels
the leading second-order energy error and that the corrected-state
Rayleigh quotient reaches fourth-order accuracy.
We establish the limit of the scalar approach by showing that fourth-order
accuracy cannot in general be guaranteed from the current CI vector,
its Rayleigh quotient, its residual, and the diagonal alone.
For a fixed Hamiltonian, the local spectrum of the projected
preconditioned problem explains how the direction of the wave-function
error determines undercorrection or overcorrection.

We test the two uses of the correction in three settings.
Adaptive sampling CI (ASCI) tests how early the correction recovers
the converged energy in a fixed selected space~\cite{ASCI2016,WilliamsYoung2023}.
Projector CI (PCI) tests how much of the energy lowering obtained by
post-diagonalization a single corrected state can recover~\cite{PCI2016,Forte2024}.
Coordinate descent FCI (CDFCI) tests how much accuracy and time can be
gained by adding the internal correction to the external perturbative
estimate, including in large Cr$_2$ and distributed benzene
calculations~\cite{CDFCI2019,MCDFCI2025,CDFCISoftware2026,LiWu2026,PCDFCI2026}.

\Cref{sec:method} presents the correction and its matrix-free evaluation.
\Cref{sec:theory} analyzes its accuracy, optimality, and sensitivity to
inexact residuals. \Cref{sec:experiments} reports the numerical results.
Technical proofs are collected in \Cref{app:technical-proofs}.

\section{Perturbative Energy Correction}
\label{sec:method}

We work in the current variational space $\mathcal V$. Let $\vect{v}$
be the normalized CI coefficient vector, $H$ the Hamiltonian projected
onto $\mathcal V$, and $D$ its diagonal. Write $R(\vect{u})=
(\vect{u}^{\mathsf T}H\vect{u})/(\vect{u}^{\mathsf T}\vect{u})$ for the
Rayleigh quotient. The current energy and residual are
\begin{equation}
    E_0=R(\vect{v}),\qquad
    \vect{r}=(E_0I-H)\vect{v}.
    \label{eq:main-ci-residual}
\end{equation}
The residual is available whenever the solver has already computed
$H\vect{v}$. With $Q=I-\vect{v}\vect{v}^{\mathsf T}$, we obtain the Olsen
direction by solving the projected diagonal equation~\cite{Olsen1990},
\begin{equation}
    Q(D-E_0I)Q\vect{t}=\vect{r},
    \qquad \vect{v}^{\mathsf T}\vect{t}=0 .
    \label{eq:main-olsen-direction}
\end{equation}
The projection removes the component along the current iterate and
lets the correction relax coefficients within the same determinant
space. The projected diagonal operator is assumed positive definite
on $\vect{v}^{\perp}$. \Cref{app:olsen-method} derives this equation
from a perturbative partitioning, and \Cref{app:M-assumption} gives
the precise positivity conditions.

The same correction gives two energy estimates,
\begin{equation}
    E_{\rm PE}=E_0-\vect{r}^{\mathsf T}\vect{t},
    \qquad
    E_{\rm vec}=R(\vect{v}+\vect{t}) .
    \label{eq:main-olsen-outputs}
\end{equation}
Equation~\eqref{eq:main-olsen-direction} gives the sign of the scalar
shift under the projected positivity condition,
\begin{equation}
    E_2^{\rm int}
    =-\vect{r}^{\mathsf T}\vect{t}
    =-\vect{t}^{\mathsf T}(D-E_0I)\vect{t}
    \leq 0 .
    \label{eq:main-olsen-shift-sign}
\end{equation}

To evaluate this shift, let $d_i=D_{ii}$ and choose a pivot $p$ with
$v_p\ne0$ and $d_i\ne E_0$ for $i\ne p$.
Eliminating coordinate $p$ from the orthogonality constraint and using
the Sherman--Morrison formula~\cite{ShermanMorrison1950} gives
\begin{equation}
    q_i=r_i-\frac{r_p}{v_p}v_i,\qquad
    \gamma=\frac{d_p-E_0}{v_p^2},\qquad
    E_2^{\rm int}=-S_{qq}+\frac{\gamma S_{qv}^2}{1+\gamma S_{vv}},
    \label{eq:main-olsen-scalar}
\end{equation}
where
\begin{equation}
    S_{qq}=\sum_{i\ne p}\frac{q_i^2}{d_i-E_0},\qquad
    S_{qv}=\sum_{i\ne p}\frac{q_i v_i}{d_i-E_0},\qquad
    S_{vv}=\sum_{i\ne p}\frac{v_i^2}{d_i-E_0}.
    \label{eq:main-olsen-sums}
\end{equation}
The pivot gap appears in the numerator of $\gamma$, so this
expression also handles $d_p=E_0$. In that case, the zero-gap
coordinate is the pivot. \Cref{alg:streaming-internal-correction}
accumulates the three sums in one pass over the combined support of
$\vect{v}$ and $\vect{r}$ using $O(1)$ auxiliary storage, with no
additional Hamiltonian application. Here
$n_{\cup}=\lvert\operatorname{supp}(\vect{v})\cup
\operatorname{supp}(\vect{r})\rvert$.
\Cref{sec:matrix-free-energy} gives the derivation and cost analysis.

\begin{algorithm}[H]
\caption{Evaluation of the scalar Olsen energy correction}
\label{alg:streaming-internal-correction}
\begin{algorithmic}[1]
\Require CI vector $\vect{v}$, residual $\vect{r}$, Rayleigh quotient
$E_0$, diagonal $d_i$, and admissible pivot $p$
\State $\alpha\gets r_p/v_p$, $\gamma\gets(d_p-E_0)/v_p^2$
\State $S_{qq}\gets0$, $S_{qv}\gets0$, $S_{vv}\gets0$
\ForAll{$i\in
(\operatorname{supp}(\vect{v})\cup\operatorname{supp}(\vect{r}))
\setminus\{p\}$}
    \State $q_i\gets r_i-\alpha v_i$, $w_i\gets1/(d_i-E_0)$
    \State $S_{qq}\gets S_{qq}+w_iq_i^2$
    \State $S_{qv}\gets S_{qv}+w_iq_i v_i$
    \State $S_{vv}\gets S_{vv}+w_iv_i^2$
\EndFor
\State \Return $-S_{qq}+\gamma S_{qv}^2/(1+\gamma S_{vv})$
\end{algorithmic}
\end{algorithm}

When the corrected wave function is needed, the same sums give
$\beta=S_{qv}/(1+\gamma S_{vv})$. The correction vector is
\begin{equation}
    t_i=\frac{q_i-\gamma\beta v_i}{d_i-E_0}\quad(i\ne p),
    \qquad
    t_p=-\frac{\beta}{v_p}.
    \label{eq:main-olsen-vector}
\end{equation}
The pivot component enforces $\vect{v}^{\mathsf T}\vect{t}=0$.
Evaluating the Rayleigh quotient of the corrected state requires
one additional Hamiltonian application $H\vect{t}$.
Both estimates are obtained by post-processing the current iterate.

\section{Perturbative Energy Error Analysis}
\label{sec:theory}

Following the near-diagonal setting of Notay~\cite{Notay2004}, we
consider
\begin{equation}
    H(\eps)=D+\eps B,\qquad \diag(B)=0,\qquad d_1<d_i\quad(i>1).
    \label{eq:main-near-diagonal}
\end{equation}
For a normalized iterate at distance $O(\eps)$ from the ground-state
eigenvector, the Olsen direction cancels the leading wave-function
error. Writing $\lambda_1$ for the lowest eigenvalue, we obtain
\begin{equation}
    E_0-\lambda_1=O(\eps^2),\qquad
    E_{\rm PE}-\lambda_1=O(\eps^3),\qquad
    E_{\rm vec}-\lambda_1=O(\eps^4).
    \label{eq:main-error-orders}
\end{equation}
The proof of \Cref{thm:PE-superconvergence} is given in
\Cref{app:olsen-theory}.
Fourth-order accuracy cannot in general be guaranteed from
$(\vect{v},E_0,\vect{r},D)$ alone. The same inputs can correspond to
Hamiltonians with ground-state energies that differ at third order.

For the Rayleigh quotient of the corrected state, the exact identity
\begin{equation}
    E_{\rm vec}=E_0+
    \frac{E_2^{\rm int}+\vect{t}^{\mathsf T}(H-D)\vect{t}}
         {1+\|\vect{t}\|_2^2}
    \label{eq:main-rayleigh-expansion}
\end{equation}
shows the additional off-diagonal term evaluated with $H\vect{t}$.
\Cref{tab:cost-accuracy} summarizes the resulting accuracy and cost
trade-off.

\begin{table}[ht]
\centering
\caption{
Additional computational cost and asymptotic energy errors
of the three estimators under the assumptions of
\Cref{thm:PE-superconvergence}.
The residual $\vect{r}$ or Hamiltonian action $H\vect{v}$
is assumed to be available.
}
\label{tab:cost-accuracy}
\begin{tabular}{lll}
\toprule
Estimator & Additional work & Energy error\\
\midrule
$E_0$
& none
& $\mathcal{O}(\eps^2)$\\
$E_{\mathrm{PE}}$
& $\mathcal{O}(n_{\cup})$; no additional $H\vect{t}$
& $\mathcal{O}(\eps^3)$\\
$E_{\mathrm{vec}}$
& form $\vect{t}$; one additional $H\vect{t}$
& $\mathcal{O}(\eps^4)$\\
\bottomrule
\end{tabular}
\end{table}

For a fixed Hamiltonian, the local generalized spectrum of the
projected preconditioned problem determines the effect of the
correction. Let $\mu_j$ be its generalized eigenvalues and $a_j$ the
coefficients of the local wave-function error in the corresponding
eigenbasis. The leading quadratic contributions to the energy errors
are
\begin{equation}
    \sum_j\mu_j a_j^2,\qquad
    \sum_j\mu_j(1-\mu_j)a_j^2,\qquad
    \sum_j\mu_j(1-\mu_j)^2a_j^2
    \label{eq:main-quadratic-errors}
\end{equation}
for $E_0$, $E_{\rm PE}$, and $E_{\rm vec}$, respectively. The scalar
estimate can therefore pass below
the ground-state energy, while the corrected-state Rayleigh quotient
retains its variational upper bound. The modal expansion and the
effect of inexact Hamiltonian actions are derived in
\Cref{app:olsen-theory,sec:modal-interpretation}.

\section{Numerical Results}
\label{sec:experiments}

We investigate the performance of the Olsen correction in three
deterministic CI methods: adaptive sampling configuration interaction
(ASCI), projector configuration interaction (PCI), and coordinate
descent full configuration interaction (CDFCI).
The ASCI and PCI calculations used MACIS~0.1 (commit \texttt{c103c74fa5})
and Forte~0.4.3 (commit \texttt{a6fa5f0289}), respectively, with our
Olsen post-processing implementations. The upstream source archives
are available for
\href{https://github.com/wavefunction91/MACIS/archive/c103c74fa547a191a86c423f9d2c578fd9f0310a.zip}{MACIS}
and
\href{https://github.com/evangelistalab/forte/archive/a6fa5f0289ef33717960e17fef1eaa70851a6391.zip}{Forte}.
The CDFCI calculations used version~1.2.0, available from the
\href{https://github.com/CDFCI/CDFCI/releases/tag/v1.2.0}{CDFCI release page}.
The corrections are evaluated during the CI iterations without
altering the coefficient updates. We compare the original Rayleigh
quotient $E_0$, the scalar corrected energy $E_{\rm PE}$, and, where
applicable, the corrected-state Rayleigh quotient $E_{\rm vec}$.

The molecular systems and reference energies for the cc-pVDZ
calculations are listed in \Cref{tab:shared-molecular-settings}.
The O--H bond length and H--O--H angle in H$_2$O are
approximately $0.97551$~\AA{} and $110.56524^\circ$, respectively.
The bond lengths of C$_2$ and N$_2$ are $1.24253$~\AA{}
and $1.12080$~\AA{}, respectively.
We also consider a stretched N$_2$ molecule with a bond length
of $2.0$~\AA{} in the ASCI calculations.

To distinguish the error due to incomplete coefficient convergence
from that due to truncation of the determinant space, we use two
energy references. The converged Ritz energy $E_{\mathcal{V}}$
measures the former within a fixed variational space, whereas
$E_{\rm ref}$, obtained from previous CDFCI calculations,
serves as a numerical reference for the near-FCI energy.
For a given tolerance, we record the first iteration at which
the absolute energy deviation from the corresponding reference
falls below that tolerance.
These tolerances are used for comparison rather than as stopping
criteria for the CI iterations.

\begin{table}[tbp]
 \centering
\caption{
Molecular systems, numbers of electrons ($N_e$) and spatial
orbitals ($N_{\rm orb}$), and reference energies obtained
from previous CDFCI calculations.
}
 \label{tab:shared-molecular-settings}
 \begin{tabular}{lrrr}
 \toprule
 System & $N_e$ & $N_{\mathrm{orb}}$ & Reference energy (Ha)\\
 \midrule
 H$_2$O & $10$ & $24$ & $-76.2418600697$\\
 C$_2$ & $12$ & $28$ & $-75.7319603747$\\
 N$_2$ & $14$ & $28$ & $-109.2821730115$\\
 \bottomrule
 \end{tabular}
\end{table}

\subsection{Olsen Correction across CI Methods}
\label{sec:cross-method-postprocessing}

\subsubsection{Adaptive Sampling Configuration Interaction}
\label{sec:asci-extension}

ASCI~\cite{ASCI2016,Tubman2020ModernASCI} iteratively enlarges the variational space and
optimizes the CI coefficients within each selected space.
We apply the Olsen correction to the Davidson iterates in the
open-source MACIS implementation of ASCI.
The scalar correction reuses the Ritz vector, its residual,
and the Hamiltonian diagonal, while the evaluation of
$E_{\rm vec}$ requires one additional Hamiltonian application.

\begin{figure}[htbp]
 \centering
 \includegraphics[width=\linewidth]{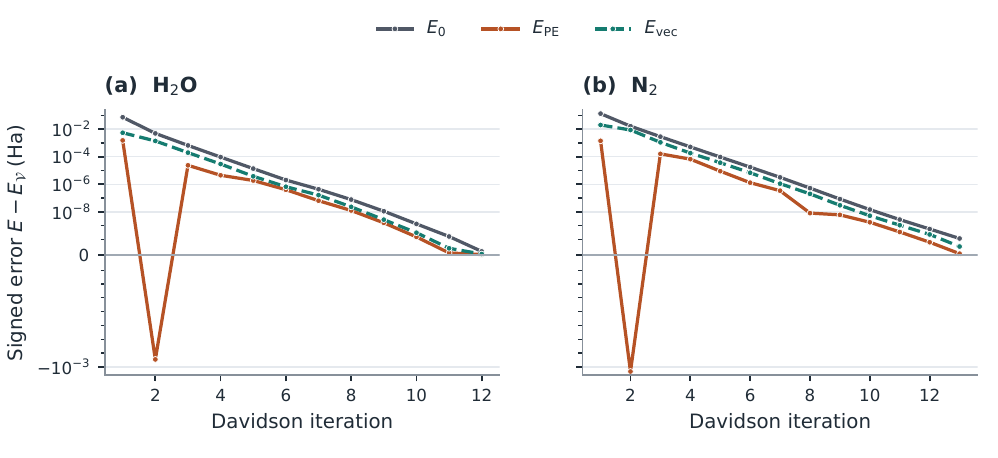}
\caption{
Energy errors of the Davidson iterates and their Olsen-corrected
estimates for (a) H$_2$O and (b) N$_2$ in the final ASCI spaces
of $2\,000\,000$ determinants.
The curves show $E_0$, $E_{\rm PE}$, and $E_{\rm vec}$.
The reference energy is the converged Ritz value $E_{\mathcal V}$ in each space.
A symmetric logarithmic scale with a linear region of
$10^{-10}$~Ha is used to display both positive and negative errors.
}
 \label{fig:asci-wavefunction}
\end{figure}

\begin{table}[htbp]
 \centering
\caption{
First Davidson iteration satisfying $|E-E_{\mathcal V}|<\tau$
for each energy estimate and tolerance $\tau$.
All estimates are evaluated along the same Davidson trajectory.
}
 \label{tab:asci-wavefunction}
 \begin{tabular}{llrrr}
 \toprule
 System & Tolerance (Ha) & $E_0$ & $E_{\rm PE}$ & $E_{\rm vec}$\\
 \midrule
 H$_2$O & $10^{-6}$ & $7$ & $6$ & $6$\\
        & $10^{-8}$ & $10$ & $9$ & $9$\\
 N$_2$  & $10^{-6}$ & $8$ & $7$ & $8$\\
        & $10^{-8}$ & $11$ & $8$ & $10$\\
 C$_2$  & $10^{-6}$ & $18$ & $17$ & $17$\\
        & $10^{-8}$ & $22$ & $21$ & $21$\\
 \bottomrule
 \end{tabular}
\end{table}

For the three molecular systems in \Cref{tab:shared-molecular-settings}, we use
a target
variational space of $2\,000\,000$ determinants.
The orbital ordering for C$_2$ and N$_2$ is chosen so that
the initial determinant corresponds to the Hartree--Fock occupation.
The Davidson solver uses a residual tolerance of $10^{-10}$,
a maximum subspace dimension of $80$, and a Hamiltonian element
threshold of $10^{-14}$.
We examine the Davidson iterations in the final selected space.
Convergence is reached after $24$, $42$, and $27$ iterations for
H$_2$O, C$_2$, and N$_2$, respectively.

\Cref{fig:asci-wavefunction} compares the energy errors before and after the
Olsen correction for H$_2$O and N$_2$.
Both systems exhibit overcorrection of the scalar energy at
the second Davidson iteration. For N$_2$, the scalar estimate
lies $2.175\times10^{-3}$~Ha below the converged Ritz energy.
Nevertheless, both the scalar estimate and the corrected-state
Rayleigh quotient improve the energy accuracy at several
subsequent iterations.
For H$_2$O, the corrected-state Rayleigh quotient reduces
the energy error at iteration $9$ from $1.126\times10^{-8}$ to
$2.751\times10^{-9}$~Ha.
For N$_2$, the corresponding error at iteration $10$ decreases
from $1.478\times10^{-8}$ to $5.263\times10^{-9}$~Ha.
As shown in \Cref{tab:asci-wavefunction}, the scalar correction reaches the
prescribed energy tolerances one to three iterations earlier
than the original Ritz values.
In the final selected spaces, the Davidson solve times, after
subtracting the time spent on the Olsen and corrected-state
Rayleigh-quotient evaluations and on timing output, were
30.552, 83.500, and 32.006~s for H$_2$O, C$_2$, and N$_2$,
respectively. Evaluating the scalar Olsen correction at every
iteration took 0.393, 0.662, and 0.452~s in total, corresponding to
1.29\%, 0.79\%, and 1.41\% of the respective Davidson solve times.
At the $10^{-8}$~Ha tolerance relative to $E_{\mathcal V}$,
the recorded times to the first qualifying iterate are
$5.91$, $18.72$, and $5.07$~s for $E_0$, compared with
$5.28$, $17.28$, and $3.23$~s for $E_{\rm PE}$, respectively.
The latter times include the cumulative cost of the scalar correction
through that iterate. These times are obtained retrospectively
from the recorded Davidson trajectories in the final selected spaces.

We further test the correction for stretched N$_2$ at a bond
length of $2.0$~\AA{}, using the same number of determinants.
The final Davidson solve converges in $65$ iterations.
The corrected-state Rayleigh quotient reaches an energy error
below $10^{-6}$~Ha at iteration $28$, one iteration earlier than
the original Ritz value.
However, at iterations $2$, $3$, $4$, and $6$, the correction raises
the Rayleigh quotient by as much as $0.05595$~Ha.
This example illustrates that a full Olsen step does not
necessarily improve the wave function far from convergence.

\subsubsection{Projector Configuration Interaction}
\label{sec:pci-extension}

PCI~\cite{PCI2016} employs importance screening to construct
and propagate the CI wave function.
We use its open-source implementation in Forte to study
H$_2$O/cc-pVDZ with a path-selection threshold of
$\eta=5\times10^{-6}$.
At each reporting iteration, the Rayleigh quotient and the Olsen
correction are evaluated using the Hamiltonian restricted to the
current determinant space, without path screening.
For comparison, we also perform a post-diagonalization in the
same space using the eigensolver in Forte, without restarting
from the current PCI coefficients.
Neither the Olsen correction nor the post-diagonalization
affects the subsequent PCI iterations.

\begin{figure}[htbp]
 \centering
 \includegraphics[width=.85\linewidth]{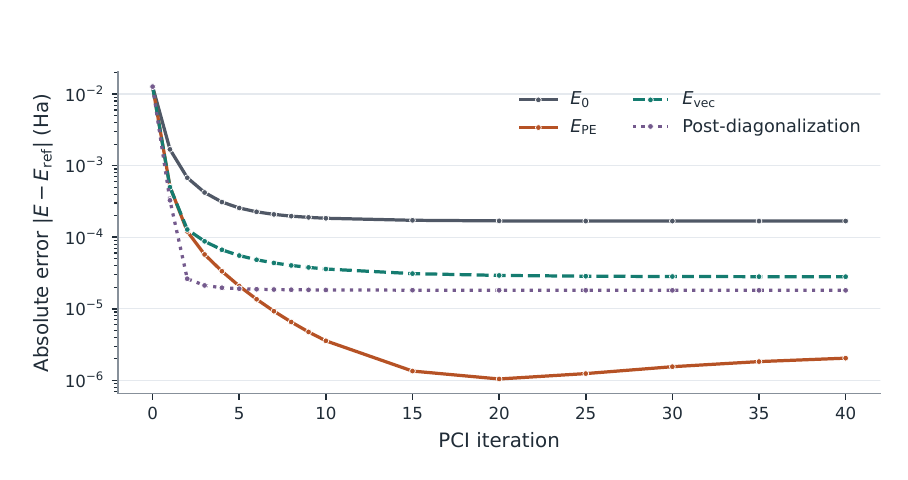}
\caption{
Energy estimates along the PCI iteration for H$_2$O/cc-pVDZ
with an importance-screening threshold of $\eta=5\times10^{-6}$.
The vertical axis shows $|E-E_{\rm ref}|$, where
$E_{\rm ref}=-76.2418600697$~Ha is the numerical reference
energy from the CDFCI calculation for the same H$_2$O/cc-pVDZ
Hamiltonian.
The four estimates are $E_0$, $E_{\rm PE}$, $E_{\rm vec}$,
and the post-diagonalization energy.
All four estimates are evaluated in the same determinant space
at each iteration.
The space contains $2\,838\,647$ determinants at iteration $40$.
}
 \label{fig:pci-wavefunction}
\end{figure}

As shown in \Cref{fig:pci-wavefunction}, the original PCI energy gradually
stagnates, whereas the Olsen correction substantially reduces
the energy deviation.
At iteration $40$, the original and corrected-state Rayleigh
quotients differ from $E_{\rm ref}$ by $168.414$ and
$28.080$~$\mu$Ha, respectively, compared with
$18.108$~$\mu$Ha after post-diagonalization.
A single Olsen correction thus removes $93.4\%$ of the energy
difference between the PCI state and the post-diagonalized state.
The scalar corrected energy is even closer to $E_{\rm ref}$,
with a deviation of only $2.042$~$\mu$Ha.
However, it lies $16.066$~$\mu$Ha below the post-diagonalization
energy, indicating an overcorrection of the internal energy error.

At iteration $40$, evaluating the scalar correction takes
$35.334$~s, including the construction of the internal Hamiltonian
action and the computation of $H\vect{c}$.
Constructing the corrected wave function and evaluating its
Rayleigh quotient require an additional $4.476$~s, giving a
total time of $39.810$~s.
By comparison, post-diagonalization takes $217.176$~s.
The Olsen correction therefore recovers most of the energy
improvement obtained by post-diagonalization at a substantially
lower computational cost.

\subsubsection{Coordinate Descent Full Configuration Interaction}
\label{sec:cdfci-benchmarks}
\label{sec:h2o-convergence}

CDFCI~\cite{CDFCI2019} optimizes the CI coefficients through
coordinate descent.
We use its parallel block-coordinate implementation~\cite{MCDFCI2025},
in which up to $64$ coordinates are updated at each block iteration.
The Hamiltonian action maintained during the iteration allows
the Olsen correction to be evaluated without an additional
Hamiltonian application.

We combine the Olsen correction with the external perturbative
correction of IP-CDFCI~\cite{PCDFCI2026}.
CDFCI stores the variational coefficient vector $\vect{c}$ and
a compressed approximation $\vect{b}$ to $H\vect{c}$.
IP-CDFCI applies a second-order energy correction
$\Delta E_{\rm IP}$ to the external space $\mathcal{W}$
spanned by stored determinants with $c_i=0$ and $b_i\ne 0$.
The Olsen correction $E_2^{\rm int}$ acts on the
internal space $\mathcal{V}$ spanned by determinants with
$c_i\ne 0$.
Since $Q$ acts as the identity on $\mathcal{W}$, the projected
diagonal correction equation decouples into independent equations
on $\mathcal{V}$ and $\mathcal{W}$, making the two energy
corrections additive.
We compare three energy estimates,
\begin{equation}
  E_0,\qquad
  E_{\rm IP}=E_0+\Delta E_{\rm IP},\qquad
  E_{\rm IP+O}=E_0+\Delta E_{\rm IP}+E_2^{\rm int}.
  \label{eq:benchmark-estimators}
\end{equation}

The three energy estimates are first compared along a single
CDFCI run for H$_2$O/cc-pVDZ, with a compression threshold
of $z_{\rm th}=0$.
The calculation consists of $5\,000\,000$ block iterations,
with energy estimates evaluated every $10\,000$ iterations.

\begin{figure}[htbp]
  \centering
  \includegraphics[width=\linewidth]{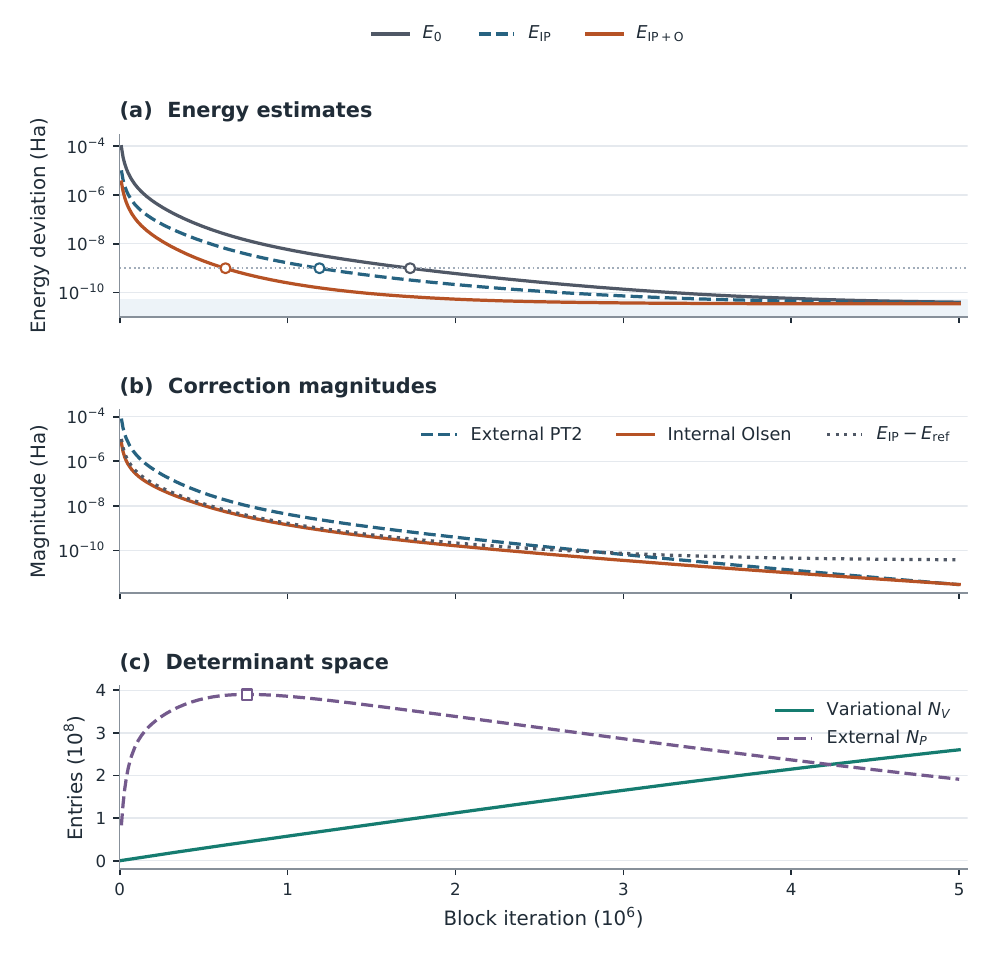}
\caption{
Energy convergence and determinant-space growth in the
CDFCI calculation of H$_2$O/cc-pVDZ.
(a) Energy deviations from $E_{\rm ref}=-76.2418600697$~Ha.
The circles on the horizontal guide mark the first reports within
$10^{-9}$~Ha of $E_{\rm ref}$. The shaded region indicates the
rounding scale of the reference energy.
(b) Magnitudes of the external PT2 and internal Olsen corrections,
together with the residual energy deviation $E_{\rm IP}-E_{\rm ref}$.
(c) The numbers of nonzero CI coefficients $N_V$ and stored external
determinants $N_P=N_Z-N_V$, where $N_Z$ is the total number of stored
entries. The square marks the maximum of $N_P$.
All panels use the same CDFCI trajectory.
}
  \label{fig:h2o-convergence}
\end{figure}

\begin{table}[htbp]
  \centering
\caption{
First recorded CDFCI block iteration satisfying
$|E-E_{\rm ref}|<\tau$ for H$_2$O/cc-pVDZ.
Energy estimates are evaluated every $10\,000$ block steps
along the same trajectory, without interpolation.
}
  \label{tab:h2o-target-steps}
  \begin{tabular}{crrr}
    \toprule
    Target (Ha) & $E_0$ & $E_{\rm IP}$ & $E_{\rm IP+O}$ \\
    \midrule
    $10^{-5}$ & $50\,000$ & $20\,000$ & $10\,000$ \\
    $10^{-6}$ & $160\,000$ & $60\,000$ & $30\,000$ \\
    $10^{-7}$ & $400\,000$ & $210\,000$ & $100\,000$ \\
    $10^{-8}$ & $850\,000$ & $540\,000$ & $280\,000$ \\
    $10^{-9}$ & $1\,730\,000$ & $1\,190\,000$ & $630\,000$ \\
    \bottomrule
  \end{tabular}
\end{table}

\hyperref[fig:h2o-convergence]{\Cref*{fig:h2o-convergence}(a)} shows the energy
deviations from $E_{\rm ref}$
and the growth of the variational and external spaces.
Throughout the recorded iterations, the three energy estimates
satisfy
\begin{equation}
    E_{\rm ref}<E_{\rm IP+O}<E_{\rm IP}<E_0.
\end{equation}
The Olsen correction consistently improves the energy estimate
beyond the external IP correction.
As shown in \hyperref[fig:h2o-convergence]{\Cref*{fig:h2o-convergence}(b)}, the
magnitudes of the internal and
external corrections are comparable over a substantial portion
of the iteration history.
The error due to incomplete coefficient convergence therefore
remains relevant even when an external perturbative correction
is applied.

\Cref{tab:h2o-target-steps} compares the numbers of block iterations at which
the
three energy estimates first reach the prescribed tolerances.
For a tolerance of $10^{-9}$~Ha relative to $E_{\rm ref}$,
$E_0$, $E_{\rm IP}$, and $E_{\rm IP+O}$ reach the target after
$1\,730\,000$, $1\,190\,000$, and $630\,000$ block iterations, respectively.
The combined correction thus reaches this tolerance using
$36.4\%$ of the block iterations for the original Rayleigh
quotient and $52.9\%$ of those for IP alone.
The directly measured correction time accounts for only
$4.17\%$ of the total runtime.
At later iterations, the deviations become comparable to
the rounding scale of the reference energy, limiting the
assessment of further improvements.

We next perform independent CDFCI calculations for C$_2$
and N$_2$ to assess the computational benefit of the Olsen
correction.
The compression thresholds are $z_{\rm th}=3\times10^{-8}$
for C$_2$ and $z_{\rm th}=5\times10^{-7}$ for N$_2$.
Each variant is initialized independently.

\begin{figure}[tbp]
  \centering
  \includegraphics[width=\linewidth]{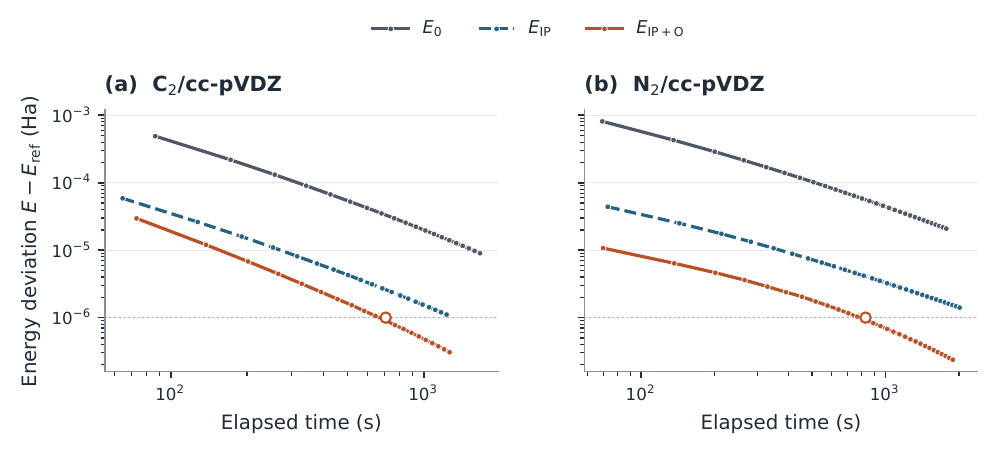}
\caption{
Energy deviations from the reference energies versus elapsed
time for (a) C$_2$/cc-pVDZ with $z_{\rm th}=3\times10^{-8}$
and (b) N$_2$/cc-pVDZ with $z_{\rm th}=5\times10^{-7}$.
The three variants are run independently.
For each system, the curves cover the same intermediate
iteration window of $200\,000$ and $300\,000$ block steps, respectively.
Open circles indicate the first crossing of the $10^{-6}$~Ha
target within the displayed interval.
The elapsed times include correction evaluation and reporting,
but exclude integral loading and initial hash-table allocation.
}
  \label{fig:cdfci-benchmark}
\end{figure}

\Cref{fig:cdfci-benchmark} compares the energy deviations as functions of
elapsed time.
For an energy tolerance of $10^{-6}$~Ha relative to
$E_{\rm ref}$, the Olsen correction reduces the time required
by IP-CDFCI from $1349.51$ to $706.21$~s for C$_2$ and from
$2675.12$ to $829.17$~s for N$_2$.
These correspond to speedup factors of
$1.91$ and $3.23$, respectively.
The corresponding factors at a tolerance of $10^{-5}$~Ha
are $1.56$ and $3.04$.
Compared with the original CDFCI energy estimate, the combined
internal and external corrections reach the $10^{-6}$~Ha
target $8.15$ and $13.99$ times sooner for C$_2$ and N$_2$,
respectively.

To assess the additional computational cost of the Olsen
correction, we compare the total runtimes of IP-CDFCI with
and without the correction over the same number of block iterations.
We use $3\,000\,000$ iterations for C$_2$ and $2\,600\,000$ for N$_2$.
Define the relative difference in runtime as
\begin{equation}
    \eta_{\rm O}
    =\frac{T_{\rm IP+O}-T_{\rm IP}}{T_{\rm IP}}.
\end{equation}
As shown in \Cref{tab:cdfci-overhead}, the measured runtime differences are
$3.28\%$ for C$_2$ and $-1.97\%$ for N$_2$.
Since the variants are run independently, these differences
cannot be attributed solely to the cost of the Olsen correction.
The directly measured correction times are $10.497$ and
$11.093$~min, respectively, accounting for a small fraction
of the total runtimes.

\begin{table}[tbp]
  \centering
  \small
\caption{
Total elapsed times of IP-CDFCI with and without the Olsen
correction after $3\,000\,000$ block steps for C$_2$ and
$2\,600\,000$ block steps for N$_2$.
The last column gives the measured time spent on correction
setup, refresh, and evaluation, excluding some maintenance
during the CI iteration.
}
  \label{tab:cdfci-overhead}
  \begin{tabular}{lrrrr}
    \toprule
    System & \(T_{\rm IP}\) (min)& \(T_{\rm IP+O}\) (min) & $\eta_{\rm O}$ &
    Correction Time (min) \\
    \midrule
    C$_2$ & $278.552$ & $287.678$ & $+3.276\%$ & $10.497$ \\
    N$_2$ & $286.622$ & $280.980$ & $-1.968\%$ & $11.093$ \\
    \bottomrule
  \end{tabular}
\end{table}

\subsection{\texorpdfstring{CDFCI Cr$_2$ Benchmark}{CDFCI Cr2 Benchmark}}
\label{sec:cr2-benchmark}

The chromium dimer is a demanding multireference test case for
high-accuracy electronic structure calculations
~\cite{KurashigeYanai2009,Larsson2022Cr2}.
To examine the performance of the Olsen correction in a
large-scale CI calculation, we consider Cr$_2$ in the Ahlrichs
basis set, correlating $48$ electrons in $42$ spatial orbitals.
We use a compression threshold of $z_{\rm th}=3.7\times10^{-5}$
and perform $11\,039\,874$ block iterations, with a total runtime
of $67.33$~h.
The final wave function contains approximately $6.70\times10^8$
nonzero CI coefficients.

\begin{figure}[htbp]
  \centering
  \includegraphics[width=\linewidth]{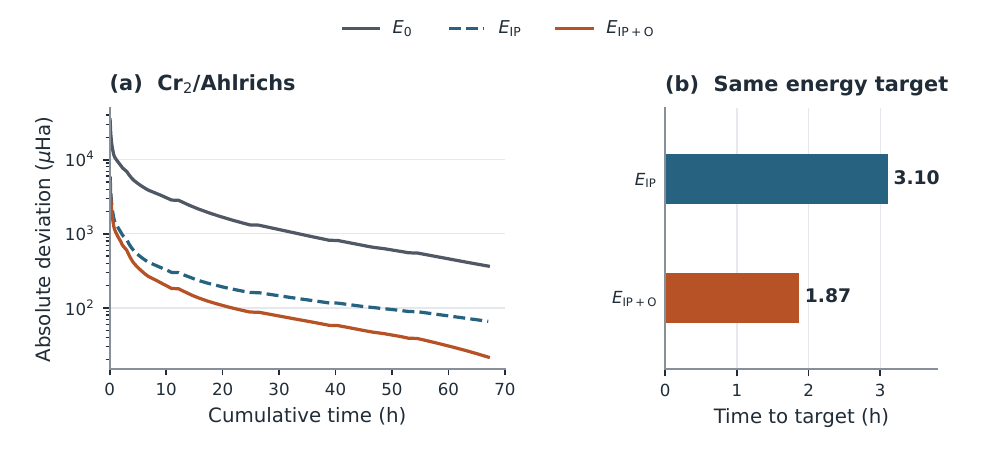}
\caption{
Energy convergence for Cr$_2$/Ahlrichs using $64$ threads.
(a) Absolute deviations of $E_0$, $E_{\rm IP}$, and
$E_{\rm IP+O}$ from the reference energy
$E_{\rm ref}=-2086.443580$~Ha.
(b) Cumulative times at which the two corrected estimators reach the
common target $-2086.442773$~Ha. All estimates are evaluated along
the same CDFCI trajectory.
The final determinant space contains $N_V=670\,056\,087$
nonzero CI coefficients and $N_Z=2\,074\,284\,457$ stored entries.
}
  \label{fig:cr2-convergence}
\end{figure}

\Cref{fig:cr2-convergence} compares the convergence of $E_0$, $E_{\rm IP}$,
and $E_{\rm IP+O}$ along the same CDFCI trajectory, using
$E_{\rm ref}=-2086.443580$~Ha as the reference energy.
At the final report, adding the internal Olsen correction to
external PT2 reduces the absolute reference deviation from
$65.80$ to $21.61$~$\mu$Ha, a $3.04$-fold reduction
(\Cref{tab:cr2-endpoint}).

\begin{table}[htbp]
  \centering
  \caption{Cr$_2$/Ahlrichs energies at the final report after
  $11\,039\,874$ block iterations and $67.33$~h. The reference
  deviation is measured from $E_{\rm ref}=-2086.443580$~Ha.}
  \label{tab:cr2-endpoint}
  \begin{tabular}{lrr}
    \toprule
    Estimate & Total energy (Ha) & Absolute deviation ($\mu$Ha) \\
    \midrule
    Variational $E_0$ & $-2086.4432141366$ & $365.86$ \\
    $E_{\rm IP}$ & $-2086.4435142043$ & $65.80$ \\
    $E_{\rm IP+O}$ & $\boldsymbol{-2086.4435583898}$ & $\boldsymbol{21.61}$ \\
    \bottomrule
  \end{tabular}
\end{table}

As a literature reference, the semistochastic heat-bath configuration
interaction (SHCI) benchmark of Li et al. reports a variational
energy of $-2086.442773$~Ha with $148\,589\,206$ determinants
and a variational-stage time of $10\,981$~s
\cite[Supplemental Material, Table~I]{Li2020Cr2}.
Because the hardware and timing conditions differ from those of our
calculations, these SHCI data are included only as a reference and
are not used for a performance comparison between SHCI and CDFCI.
\Cref{tab:cr2-target-times} reports the times at which the three CDFCI energy
estimates reach the same energy.
Along this CDFCI trajectory, adding the internal Olsen correction
reduces the time to reach this target from $11\,176$~s for
$E_{\rm IP}$ to $6\,728$~s for $E_{\rm IP+O}$.
This corresponds to a $39.8\%$ reduction in time, with $14.855$ million
nonzero coefficients at the crossing compared with $23.069$ million
for external PT2 alone.

\begin{table}[htbp]
  \centering
\caption{
Elapsed time and number of nonzero CI coefficients $N_V$
at the SHCI variational target energy of $-2086.442773$~Ha
for Cr$_2$/Ahlrichs.
The CDFCI results are obtained by linear interpolation
between consecutive reports bracketing the first crossing
of the target energy along the same trajectory.
The SHCI results are taken from Li et al.~\cite{Li2020Cr2}
and are included only as a literature reference.
}
  \label{tab:cr2-target-times}
  \begin{tabular}{llrr}
    \toprule
    Estimate & Energy type & Time (s) & $N_V$ ($10^6$) \\
    \midrule
    SHCI & Variational & $10\,981$ & $148.589$ \\
    $E_0$ (CDFCI) & Variational & $145\,909$ & $388.456$ \\
    $E_{\rm IP}$ (CDFCI+IP) & Nonvariational & $11\,176$ & $23.069$ \\
    $E_{\rm IP+O}$ (CDFCI+IP+Olsen) & Nonvariational & $6\,728$ & $14.855$ \\
    \bottomrule
  \end{tabular}
\end{table}

\subsection{Distributed IP-CDFCI Benchmark for Benzene}
\label{sec:benzene-benchmark}

Benzene has served as a benchmark for near-FCI methods in a
blind comparison of ground-state electronic energies
~\cite{Eriksen2020Benzene}.
We performed an IP-CDFCI calculation for benzene with a compression
threshold of $z_{\rm th}=10^{-5}$ on $1024$ CPU cores
($32$ MPI ranks with $32$ threads per rank). The run completed
$800\,000$ block iterations in approximately $24$~h,
with up to $64$ coordinates updated per block.
At the final report, the variational energy was $-231.537796$~Ha.
External PT2 lowered the estimate to $-231.565683$~Ha, and adding
internal Olsen yielded $-231.566020$~Ha.
The full trajectory and fit are shown in \Cref{fig:benzene-convergence}.

\begin{figure}[tbp]
  \centering
  \includegraphics[width=.87\linewidth]{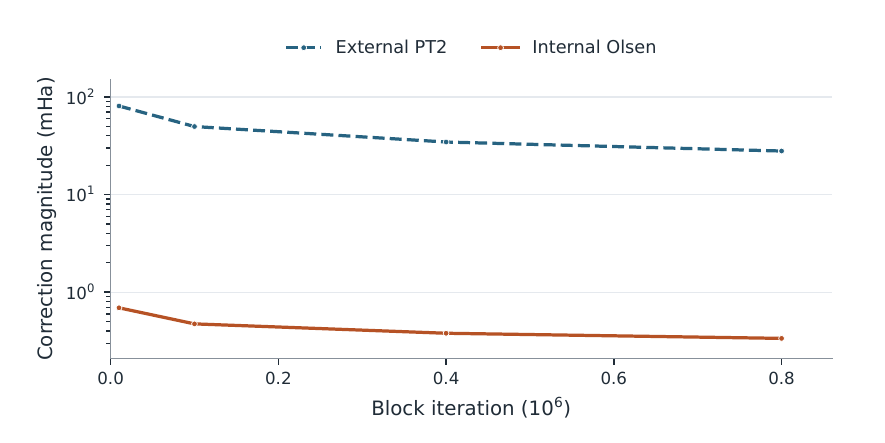}
  \caption{Magnitudes of the external PT2 and internal Olsen energy
  corrections at four reporting points along the same benzene
  IP-CDFCI trajectory. Both corrections are negative. The vertical
  axis is logarithmic.}
  \label{fig:benzene-corrections}
\end{figure}

The external PT2 and internal Olsen corrections were recorded
separately at $80$ reporting points. Both corrections were negative
at every report, and their magnitudes decreased with iteration
(\Cref{fig:benzene-corrections}). The magnitude of external PT2 was
approximately $83$ to $117$ times that of internal Olsen.
At the final report, the two corrections were $-27.887$ and
$-0.337$~mHa, respectively. The internal contribution accounted for
$1.19\%$ of the combined correction at this iteration.

Linear extrapolation against the external PT2 correction is commonly
used in selected CI and has been analyzed for benzene
~\cite{BurtonLoos2024}.
Here we use the combined external and internal correction for an
empirical fit along the IP-CDFCI trajectory.
As shown in \Cref{fig:benzene-convergence}(b), we fitted $E_0$ as a linear
function of the combined correction
$\Delta E=E_{\rm IP+O}-E_0$ using $70$ reports from block iterations
$110\,000$ through $800\,000$. The fit gives $R^2=0.99993$ over
this interval. The intercept at $\Delta E=0$ yields an empirical
extrapolated estimate of $-231.5744$~Ha, approximately
$8.36$~mHa below the final directly corrected energy.

\subsection{Discussion}
\label{sec:solver-modal-discussion}

The numerical results show that the effectiveness of the
Olsen correction varies with the CI iterate.
While the scalar correction often improves the energy accuracy,
it may also overcorrect the energy, as observed in the ASCI
and PCI calculations.
Moreover, the stretched N$_2$ example shows that even the
corrected-state Rayleigh quotient can exceed that of the
original iterate.

The local spectral analysis in \Cref{sec:modal-interpretation} links
these outcomes to the direction of the coefficient error. The scalar
estimate can undershoot the variational minimum while still decreasing
the absolute energy error. The corrected-state Rayleigh quotient
retains the variational bound, and its change depends on the modes
present in the original iterate.

In the CDFCI calculations, however, the internal Olsen
correction is combined with an external perturbative
correction.
The fact that $E_{\rm IP+O}$ remains above $E_{\rm ref}$
for H$_2$O does not necessarily imply that the internal
energy error is underestimated, since the combined estimate
also contains the error of the external IP correction.

\section{Conclusions}
\label{sec:conclusion}

The projected diagonal Olsen correction makes it possible to improve
the energy reported by a CI iterate before its coefficients have fully
converged.
When the CI vector, residual, and Hamiltonian diagonal are available,
the scalar correction uses these quantities in a single pass.
It cancels the leading second-order energy error for nearly diagonal
Hamiltonians. The resulting third-order accuracy is optimal for an
estimator restricted to those inputs.
Evaluating the Rayleigh quotient of the corrected state requires one
additional Hamiltonian application, gives fourth-order accuracy in
the same regime, and retains the variational upper bound.

These two outputs have different practical uses.
The ASCI tests show that the scalar estimator can reach a target
accuracy earlier in a Davidson solve within a fixed selected space.
The PCI tests show that a corrected wave function can recover most of
the energy lowering obtained by post-diagonalization in the same
space, even when the scalar estimate falls below the post-diagonalized
energy. The local spectral analysis explains how the error direction
of the current state governs this overcorrection.

The CDFCI results demonstrate the benefit of accounting for internal
error alongside the external perturbative correction.
For Cr$_2$, the internal correction brings the calculated energy
closer to the reference value and reduces the time to reach the
literature energy target.
In the distributed benzene run, external PT2 dominates the combined
shift, and the internal correction still lowers the final energy
estimate by $0.337$~mHa.
Together, these examples show how the relative contribution of the
internal correction can vary with the determinant space and the
state of coefficient convergence.

The numerical experiments use the correction as an energy estimator
along the original solver trajectory.
Residual-based bounds for Rayleigh quotients offer a starting
point for estimating the remaining energy error~\cite{ZhuArgentatiKnyazev2013}.
An important next step is to develop a stopping criterion that estimates
the remaining energy error directly from the current iterate.

\appendix
\section{Derivation of the Projected Diagonal Correction}
\label{app:olsen-method}

Let $\mathcal{V}=\operatorname{span}\{\lvert\Phi_i\rangle\}_{i=1}^n$
be a fixed variational space spanned by orthonormal Slater determinants,
and let $\hat H$ and $\hat 1$ denote the Hamiltonian and identity operators
restricted to $\mathcal{V}$, respectively.
We assume that the matrix representation $H\in\mathbb{R}^{n\times n}$
of $\hat H$ is real symmetric with diagonal entries
$d_i=H_{ii}=\langle\Phi_i\lvert\hat H\rvert\Phi_i\rangle$
and diagonal matrix $D=\operatorname{diag}(d_1,\ldots,d_n)$.
We assume that its lowest eigenvalue $\lambda_1$ is simple.

Consider a normalized CI iterate
\begin{equation}
    \lvert\Psi_0\rangle=\sum_{i=1}^n v_i\lvert\Phi_i\rangle,
    \quad
    \|\vect{v}\|_2 = 1,
    \label{eq:normalized-ci-iterate}
\end{equation}
where $\vect{v}\in\mathbb R^n$ is the real coefficient vector.
Its variational energy estimate is the Rayleigh quotient
$E_0=\langle\Psi_0\lvert\hat H\rvert\Psi_0\rangle = \vect{v}^{\mathsf T} H \vect{v}$.
We define the residual vector as
\begin{equation}
    \lvert r\rangle=(E_0\hat 1-\hat H)\lvert\Psi_0\rangle,
    \quad
    \vect{r}=(E_0I-H)\vect{v},
    \label{eq:ci-residual}
\end{equation}
which satisfies $\langle\Psi_0\vert r\rangle = \vect{r}^{\mathsf T}\vect{v}=0$.
Throughout this work, we assume that either $\lvert r\rangle$ or
$\hat H\lvert\Psi_0\rangle$ is already available from the CI iteration.

\subsection{Projected Diagonal Correction}

To treat the incompletely converged iterate $\lvert\Psi_0\rangle$ as the
reference state in Rayleigh--Schr\"odinger perturbation theory (RSPT),
we introduce the orthogonal projectors
\begin{equation}
    \hat P=\lvert\Psi_0\rangle\langle\Psi_0\rvert,
    \qquad \hat Q=\hat 1-\hat P.
    \label{eq:reference-projectors}
\end{equation}
Their matrix representations are $P=\vect{v}\vect{v}^{\mathsf T}$ and
$Q=I-\vect{v}\vect{v}^{\mathsf T}$.
For motivation, consider first the exact projected partitioning
$\hat H=\hat H_0+\hat H'$ with
$\hat H_0=E_0\hat P+\hat Q\hat H\hat Q$.
Using $\hat P+\hat Q=\hat 1$, $\hat P\hat H\hat P=E_0\hat P$,
and $\hat Q\hat H\lvert\Psi_0\rangle=-\lvert r\rangle$,
the perturbation simplifies immediately to the rank-at-most-two operator
\begin{equation}
    \begin{aligned}
        \hat H'
        &=\hat H-E_0\hat P-\hat Q\hat H\hat Q\\
        &=\hat P\hat H\hat Q+\hat Q\hat H\hat P
        =-\lvert\Psi_0\rangle\langle r\rvert
         -\lvert r\rangle\langle\Psi_0\rvert.
    \end{aligned}
    \label{eq:exact-projected-perturbation}
\end{equation}
By construction, $\hat H_0\lvert\Psi_0\rangle=E_0\lvert\Psi_0\rangle$
and $\langle\Psi_0\lvert\hat H'\rvert\Psi_0\rangle=0$.
Whenever
\begin{equation}
    \left.\hat Q(\hat H-E_0\hat 1)\hat Q
    \right|_{\{\lvert\Psi_0\rangle\}^{\perp}}\succ0,
    \label{eq:exact-projected-positivity}
\end{equation}
$\lvert\Psi_0\rangle$ is the nondegenerate ground state of $\hat H_0$.
Condition~\eqref{eq:exact-projected-positivity} is satisfied in CI
ground-state calculations once the iterate is sufficiently close to the
ground state; more specifically, a sufficient condition is
$E_0<(\lambda_1+\lambda_2)/2$, where $\lambda_2$ is the first
excited-state eigenvalue of $\hat H$ in $\mathcal V$~\cite{Notay2002}.
Under~\eqref{eq:exact-projected-positivity}, the exact first-order
wave-function correction $\lvert\Psi^{(1)}\rangle$ satisfies the
Jacobi--Davidson-type equation~\cite{SleijpenVanDerVorst1996}
\begin{equation}
    \hat Q(\hat H-E_0\hat 1)\hat Q\lvert\Psi^{(1)}\rangle
    =\lvert r\rangle,
    \qquad \langle\Psi_0\vert\Psi^{(1)}\rangle=0.
    \label{eq:exact-first-order-correction}
\end{equation}
with exact second-order energy correction
$\langle\Psi_0\lvert\hat H'\rvert\Psi^{(1)}\rangle
=-\langle r\vert\Psi^{(1)}\rangle$.

Solving~\eqref{eq:exact-first-order-correction} requires inverting the
projected full Hamiltonian, which is comparable in cost to diagonalizing
$\hat H$. To obtain an inexpensive correction, 
we replace $\hat H$ in this equation by its diagonal
$\hat D=\sum_i\lvert\Phi_i\rangle d_i\langle\Phi_i\rvert$.
This yields the projected diagonal
equation used in the Olsen correction~\cite{Olsen1990}.
Let $\hat M=\hat D-E_0\hat 1$, with matrix $M=D-E_0I$.
The approximate wave function
correction $\lvert\delta\Psi\rangle$ satisfies
\begin{equation}
    \hat Q\hat M\hat Q\lvert\delta\Psi\rangle=\lvert r\rangle,
    \qquad \langle\Psi_0\vert\delta\Psi\rangle=0.
    \label{eq:internal_diag}
\end{equation}
Writing $\lvert\delta\Psi\rangle=\sum_i t_i\lvert\Phi_i\rangle$,
the equivalent matrix equation is
$QMQ\vect{t}=\vect{r}$ with $\vect{v}^{\mathsf T}\vect{t}=0$.

We assume
\begin{equation}
    \left.\hat Q\hat M\hat Q
    \right|_{\{\lvert\Psi_0\rangle\}^{\perp}}\succ0.
    \label{eq:M-assumption}
\end{equation}
which ensures that $\lvert\Psi_0\rangle$ is the unique ground state of
the diagonal reference Hamiltonian
$\hat H_0^{(D)}=E_0\hat P+\hat Q\hat D\hat Q$.
Condition~\eqref{eq:M-assumption} is likewise natural in electronic
structure CI calculations: whenever $E_0<\min_i d_i$, the full diagonal
matrix $M$ is positive definite and \eqref{eq:M-assumption} holds
automatically. In particular, when the Hartree--Fock determinant has the
lowest diagonal energy $d_1=\min_i d_i$, any correlated CI iterate with
variational energy below the Hartree--Fock energy satisfies $E_0<d_1$
and therefore satisfies \eqref{eq:M-assumption}.
At the Hartree--Fock starting state
$\lvert\Psi_0\rangle=\lvert\Phi_1\rangle$ with $d_1<d_i$ for all
$i\geq2$, we have $E_0=d_1$ and $\hat M$ is singular on $\mathcal V$,
yet its projection onto $\{\lvert\Psi_0\rangle\}^{\perp}$ remains
strictly positive definite.
A complete necessary and sufficient characterization of
\eqref{eq:M-assumption} is given in
\Cref{app:M-assumption}.

The resulting second-order RSPT energy correction and scalar
post-processed energy estimate are
\begin{equation}
    \begin{aligned}
        E_{2}^{\mathrm{int}}
        &=\langle\Psi_0\lvert\hat H'\rvert\delta\Psi\rangle
        =-\langle r\vert\delta\Psi\rangle
        =-\vect{r}^{\mathsf T}\vect{t},\\
        E_{\mathrm{PE}}&=E_0+E_{2}^{\mathrm{int}}.
    \end{aligned}
    \label{eq:EO_basic}
\end{equation}
By~\eqref{eq:internal_diag} and~\eqref{eq:M-assumption}, the correction
is always nonpositive:
\begin{equation}
    E_{2}^{\mathrm{int}}
    =-\langle\delta\Psi\lvert\hat M\rvert\delta\Psi\rangle
    =-\vect{t}^{\mathsf T}M\vect{t}\leq0,
    \label{eq:internal-correction-nonpositive}
\end{equation}
with equality if and only if $\lvert r\rangle=0$.

\begin{remark}[Higher-order terms under the projected diagonal partitioning]
\label{rem:projected-diagonal-higher-orders}
With
$\hat H'_{(D)}=\hat H-\hat H_0^{(D)}$, the third-order energy correction is
\begin{equation}
    E_3^{\mathrm{int}}
    =\langle\delta\Psi\lvert\hat H'_{(D)}\rvert\delta\Psi\rangle
    =\vect{t}^{\mathsf T}(H-D)\vect{t}.
    \label{eq:internal-third-order-correction}
\end{equation}
Evaluating $E_3^{\mathrm{int}}$ cancels the leading cubic error of
$E_{\mathrm{PE}}$ in the nearly diagonal regime analyzed in \Cref{sec:theory}.
The normalized variational Rayleigh quotient $R(\vect{v}+\vect{t})$
achieves the same cancellation. Both evaluations require one additional
Hamiltonian application $H\vect{t}$.
\end{remark}

\subsection{Matrix-Free Energy Evaluation and Computational Cost}
\label{sec:matrix-free-energy}

A key practical advantage of $E_{\mathrm{PE}}$ is that
$E_2^{\mathrm{int}}=-\vect{r}^{\mathsf T}\vect{t}$ can be evaluated
directly in a single pass without ever forming or storing the correction
vector $\vect{t}$.

\paragraph{Direct formula for nonsingular $M$.}
Because $\vect{r}\perp\vect{v}$ and $\vect{t}\perp\vect{v}$, the
projected equation $QMQ\vect{t}=\vect{r}$ is equivalent to
\begin{equation}
    M\vect{t}=\vect{r}+\eta\vect{v},
    \label{eq:diagonal-lagrange-multiplier}
\end{equation}
for a scalar Lagrange multiplier $\eta\in\mathbb R$.
For nonsingular $M$, multiplying
\eqref{eq:diagonal-lagrange-multiplier} by $M^{-1}$ and enforcing
$\vect{v}^{\mathsf T}\vect{t}=0$ gives
\begin{equation}
    \vect{t}=M^{-1}\vect{r}
    -\frac{\vect{v}^{\mathsf T}M^{-1}\vect{r}}
    {\vect{v}^{\mathsf T}M^{-1}\vect{v}}M^{-1}\vect{v}.
    \label{eq:full-inverse-correction}
\end{equation}
Taking the inner product with $-\vect{r}$ yields the closed-form scalar
energy correction
\begin{equation}
    \begin{aligned}
        E_2^{\mathrm{int}}
        &=-\vect{r}^{\mathsf T}M^{-1}\vect{r}
        +\frac{(\vect{v}^{\mathsf T}M^{-1}\vect{r})^2}
        {\vect{v}^{\mathsf T}M^{-1}\vect{v}}\\
        &=-\sum_{i=1}^n\frac{r_i^2}{d_i-E_0}
        +\frac{\left(\displaystyle\sum_{i=1}^n
            \frac{v_i r_i}{d_i-E_0}\right)^2}
        {\displaystyle\sum_{i=1}^n\frac{v_i^2}{d_i-E_0}}.
    \end{aligned}
    \label{eq:direct-scalar-correction}
\end{equation}
Equation~\eqref{eq:direct-scalar-correction} immediately shows why
$E_2^{\mathrm{int}}$ is inexpensive: it reduces to accumulating three
scalar sums over the union of supports
$\operatorname{supp}(\vect{v})\cup\operatorname{supp}(\vect{r})$,
without constructing $\vect{t}$ or applying $H$.
Here, $\operatorname{supp}(\vect{x})=\{i:x_i\neq 0\}$ denotes the support
of a vector $\vect{x}$.

\paragraph{Pivot elimination near singularity.}
Although \eqref{eq:direct-scalar-correction} is exact whenever $M$ is
nonsingular, it breaks down if $E_0=d_p$ for some determinant
$\lvert\Phi_p\rangle$.
It can also suffer from catastrophic cancellation when $d_p-E_0$ is
very small, since the terms containing $1/(d_p-E_0)$ can dominate the
three sums in \eqref{eq:direct-scalar-correction}.

Both difficulties are cleanly eliminated by removing a single pivot
coordinate $p$ using the orthogonality constraint
$\vect{v}^{\mathsf T}\vect{t}=0$.
Choose an admissible pivot satisfying both $v_p\neq0$ and
$d_i-E_0\neq0$ for every $i\neq p$, so that $\tilde M$ is nonsingular.
Set $\alpha=v_p$, $\rho=r_p$, and $\mu=d_p-E_0$.
Reordering the pivot determinant first, we partition
\begin{equation}
    \vect{v}=
    \begin{pmatrix}
        \alpha\\ \tilde{\vect{v}}
    \end{pmatrix},
    \qquad
    \vect{r}=
    \begin{pmatrix}
        \rho\\ \tilde{\vect{r}}
    \end{pmatrix},
    \qquad
    M=
    \begin{pmatrix}
        \mu & 0\\
        0 & \tilde M
    \end{pmatrix},
    \label{eq:pivot-block-partition}
\end{equation}
where $\tilde M=\operatorname{diag}(\{d_i-E_0\}_{i\neq p})$
is nonsingular by the admissibility of $p$.

The orthogonality constraint $\vect{v}^{\mathsf T}\vect{t}=0$
parametrizes $\vect{t}$ in terms of $\tilde{\vect{t}}\in\mathbb R^{n-1}$ as
\begin{equation}
    \vect{t}=
    \begin{pmatrix}
        -\tilde{\vect{v}}^{\mathsf T}\tilde{\vect{t}}/\alpha\\
        \tilde{\vect{t}}
    \end{pmatrix}.
    \label{eq:pivot-correction-parametrization}
\end{equation}
Substituting \eqref{eq:pivot-block-partition} and
\eqref{eq:pivot-correction-parametrization} into \eqref{eq:internal_diag}
yields the reduced $(n-1)\times(n-1)$ symmetric positive definite system
\begin{equation}
    \left(\tilde M+c\tilde{\vect{v}}\tilde{\vect{v}}^{\mathsf T}\right)
    \tilde{\vect{t}}=\vect{q},
    \qquad
    c=\frac{\mu}{\alpha^2}=\frac{d_p-E_0}{v_p^2},
    \qquad
    \vect{q}=\tilde{\vect{r}}-\frac{\rho}{\alpha}\tilde{\vect{v}}.
    \label{eq:reduced-system}
\end{equation}
The potentially vanishing gap $\mu=d_p-E_0$ now appears only in the
numerator of $c$, rather than in a denominator.
The reduced matrix is a rank-one update of $\tilde M$.

The energy correction can be evaluated in the reduced coordinates since
\begin{equation}
    \vect{r}^{\mathsf T}\vect{t}=\vect{q}^{\mathsf T}\tilde{\vect{t}}.
    \label{eq:rt-equals-qttilde}
\end{equation}
To evaluate this scalar, define
\begin{equation}
    \begin{aligned}
    S_{qq}
    &=\vect{q}^{\mathsf T}\tilde M^{-1}\vect{q}
    =\sum_{i\neq p}\frac{q_i^2}{d_i-E_0},\\
    S_{qv}
    &=\vect{q}^{\mathsf T}\tilde M^{-1}\tilde{\vect{v}}
    =\sum_{i\neq p}\frac{q_i v_i}{d_i-E_0},\\
    S_{vv}
    &=\tilde{\vect{v}}^{\mathsf T}\tilde M^{-1}\tilde{\vect{v}}
    =\sum_{i\neq p}\frac{v_i^2}{d_i-E_0}.
    \end{aligned}
    \label{eq:reduced-scalar-sums}
\end{equation}

Applying the Sherman--Morrison formula~\cite{ShermanMorrison1950} to
\eqref{eq:reduced-system} gives
\begin{equation}
    \tilde{\vect{t}}
    =\tilde M^{-1}\vect{q}
    -\frac{c\tilde M^{-1}\tilde{\vect{v}}
        \tilde{\vect{v}}^{\mathsf T}\tilde M^{-1}\vect{q}}
    {1+c\tilde{\vect{v}}^{\mathsf T}\tilde M^{-1}\tilde{\vect{v}}}.
    \label{eq:SM-reduced-solution}
\end{equation}
Finally, evaluating
$-\vect{q}^{\mathsf T}\tilde{\vect{t}}$ yields the scalar formula
\begin{equation}
    E_2^{\mathrm{int}}
    =-S_{qq}+\frac{cS_{qv}^2}{1+cS_{vv}}.
    \label{eq:EO_scalar}
\end{equation}
At the singular boundary $\mu=d_p-E_0=0$, we simply have $c=0$ and
$E_2^{\mathrm{int}}=-S_{qq}$.
For the single-determinant reference
$\lvert\Psi_0\rangle=\lvert\Phi_1\rangle$ with $p=1$, this reduces to
$-\sum_{i\neq1}|H_{i1}|^2/(d_i-d_1)$, the standard Epstein--Nesbet
second-order correction within $\mathcal V$.

By \Cref{prop:M-assumption-characterization}, an admissible pivot always
exists under \eqref{eq:M-assumption}. If $M$ is singular, choose
its unique zero-gap coordinate, whose CI coefficient is necessarily
nonzero. Otherwise, any $p$ with $v_p\neq0$ is admissible.

\paragraph{Streaming cost.}
\Cref{alg:streaming-internal-correction} computes the three sums
in a single pass over $(\operatorname{supp}(\vect{v})\cup
\operatorname{supp}(\vect{r}))\setminus\{p\}$ within $\mathcal{V}$,
without forming $\vect{q}$ or $\vect{t}$.

Let
\begin{equation}
    n_{\cup}
    =\left|\operatorname{supp}(\vect{v})\cup\operatorname{supp}(\vect{r})\right|
    \leq\operatorname{nnz}(\vect{v})+\operatorname{nnz}(\vect{r}),
    \label{eq:union-support-size}
\end{equation}
where $\operatorname{nnz}(\vect{x})=|\operatorname{supp}(\vect{x})|$
denotes the number of nonzero entries in $\vect{x}$.
Once an admissible pivot is chosen, evaluating the correction requires
$\mathcal{O}(n_{\cup})$ floating-point operations and at most $n_{\cup}$
diagonal evaluations, without any additional application of $H$.
Since the three sums can be accumulated on the fly, only
$\mathcal{O}(1)$ additional storage is needed, provided that
$\vect{v}$ and $\vect{r}$ are stored either as sparse lists sorted
in the same order or in a shared hash table, as in CDFCI.

\section{Derivations for the Energy Error Analysis}
\label{app:olsen-theory}

To analyze the accuracy of $E_{\mathrm{PE}}$, define the Rayleigh quotient
$R(\vect{u})=(\vect{u}^{\mathsf T}H\vect{u})/
(\vect{u}^{\mathsf T}\vect{u})$ for $\vect{u}\neq0$,
and define the corrected-state Rayleigh quotient
\begin{equation}
    E_{\mathrm{vec}}:=R(\vect{v}+\vect{t}).
    \label{eq:Evec-definition}
\end{equation}

Because $\vect{t}\perp\vect{v}$ and \eqref{eq:internal_diag} gives
$\vect{t}^{\mathsf T}M\vect{t}
=\vect{t}^{\mathsf T}\vect{r}=-E_2^{\mathrm{int}}$,
expanding $(\vect{v}+\vect{t})^{\mathsf T}H(\vect{v}+\vect{t})$
using $H\vect{v}=E_0\vect{v}-\vect{r}$ yields
\begin{equation}
    E_{\mathrm{vec}}
    =E_0+
    \frac{E_2^{\mathrm{int}}+\vect{t}^{\mathsf T}(H-D)\vect{t}}
    {1+\lVert \vect{t}\rVert_2^2},
    \label{eq:corrected-estimator-expansion}
\end{equation}
and hence the exact relation between the two corrected estimators is
\begin{equation}
    E_{\mathrm{PE}}-E_{\mathrm{vec}}
    =
    \frac{
        E_2^{\mathrm{int}}\lVert \vect{t}\rVert^2
        -\vect{t}^{\mathsf T}(H-D)\vect{t}
    }{1+\lVert \vect{t}\rVert^2}.
    \label{eq:exact-PE-Rayleigh-identity}
\end{equation}
The two estimates differ through the normalization and the
off-diagonal quadratic term, whose evaluation generally requires
an additional Hamiltonian application $H\vect{t}$.

\subsection{Asymptotic Error Analysis for Nearly Diagonal Hamiltonians}

Following Notay's perturbative framework for Davidson-type
eigensolvers~\cite{Notay2004},
we study the energy correction in the limit of weak coupling between
determinants, keeping their diagonal energies fixed. Consider
\begin{equation}
    H(\eps)=D+\eps B,
    \qquad D=\diag(d_1,\ldots,d_n),
    \label{eq:nearly-diagonal-H}
\end{equation}
where $B=B^{\mathsf T}$ has $\diag(B)=0$.
The matrices $D$ and $B$ are fixed, and $\eps$ scales the off-diagonal
couplings. Ordering the determinants without loss of generality so that
$d_1\leq d_2\leq\cdots\leq d_n$, we assume that the lowest diagonal
energy is strictly simple:
\begin{equation}
    d_1<d_i,\qquad i=2,\ldots,n.
    \label{eq:simple-lowest-diagonal-energy}
\end{equation}
Physically, \eqref{eq:simple-lowest-diagonal-energy} models a
single-reference regime in which the reference determinant
$\lvert\Phi_1\rangle$, represented by $\vect{e}_1$, is the unique
nondegenerate ground state at $\eps=0$.

Partitioning $\lvert\Phi_1\rangle$ from the remaining $n-1$
determinants gives
\begin{equation}
    H=
    \begin{pmatrix}
        d_1&\eps \vect{b}^{\mathsf T}\\
        \eps \vect{b}&d_1I+G+\eps C
    \end{pmatrix},
    \label{eq:H-block-graph}
\end{equation}
where
\[
    G=\diag(d_2-d_1,\ldots,d_n-d_1)\succ0.
\]
The matrix $G$ contains the diagonal energy gaps,
$\vect{b}$ gives the couplings to the reference determinant,
and $C$ contains the couplings among the remaining determinants.

Throughout the analysis, the $\mathcal O$ notation for vectors and matrices
is understood with respect to the Euclidean norm and the spectral norm,
respectively.

For sufficiently small $\eps>0$, let $(\lambda_1,\vect{x}_1)$ be the
normalized lowest eigenpair of $H(\eps)$.
We assume that the normalized input CI iterate $\vect{v}$ approximates
$\vect{x}_1$ to order $\mathcal O(\eps)$:
\begin{equation}
    \min_{s\in\{\pm1\}}\lVert\vect{v}-s\vect{x}_1\rVert_2
    =\mathcal O(\eps).
    \label{eq:current-iterate-assumption}
\end{equation}
Because the spectral gap of $H(\eps)$ is bounded away from zero and its
spectral width remains bounded as $\eps\to0^+$,
assumption~\eqref{eq:current-iterate-assumption} is equivalent to
$E_0-\lambda_1=\mathcal O(\eps^2)$.
Moreover, since $\vect{x}_1=\pm\vect{e}_1+\mathcal O(\eps)$,
even the unperturbed reference determinant $\vect{v}=\vect{e}_1$ satisfies
\eqref{eq:current-iterate-assumption}.

\begin{theorem}[Asymptotic energy error reduction]
\label{thm:PE-superconvergence}
Let $H(\eps)$ satisfy \eqref{eq:nearly-diagonal-H}--\eqref{eq:simple-lowest-diagonal-energy},
and let the normalized iterate $\vect{v}$ satisfy
\eqref{eq:current-iterate-assumption}.
Let $\vect{t}\in\vect{v}^{\perp}$ be the unique solution
of~\eqref{eq:internal_diag}.
Choosing the signs of $\vect{x}_1$ and $\vect{v}$ so that
$(\vect{x}_1)_1>0$ and $\vect{v}^{\mathsf T}\vect{x}_1>0$,
the wave-function correction satisfies
\begin{equation}
    \vect{t}=-(\vect{v}-\vect{x}_1)+\mathcal{O}(\eps^2),
    \qquad \eps\to0^+.
    \label{eq:t-cancels-vector-error}
\end{equation}
The uncorrected Rayleigh quotient has error
$E_0-\lambda_1=\mathcal O(\eps^2)$.
The corrected estimators satisfy
\begin{equation}
    E_{\mathrm{PE}}-\lambda_1=\mathcal O(\eps^3),
    \qquad E_{\mathrm{vec}}-\lambda_1=\mathcal O(\eps^4).
    \label{eq:corrected-vector-Rayleigh-error}
\end{equation}
\end{theorem}

\begin{proof}
Align signs so that $(\vect{x}_1)_1>0$ and
$\vect{v}^{\mathsf T}\vect{x}_1>0$; then
\eqref{eq:current-iterate-assumption} gives
$\lVert\vect{v}-\vect{x}_1\rVert_2=\mathcal O(\eps)$.
Since $d_1$ is a simple lowest eigenvalue of $D$, standard
nondegenerate eigenvector perturbation theory gives
$\vect{x}_1=\vect{e}_1+\mathcal O(\eps)$. Hence
$\vect{v}=\vect{e}_1+\mathcal O(\eps)$ as well, and both first
components are strictly positive for sufficiently small $\eps>0$.
Introduce projective coordinates
\begin{equation}
    \begin{gathered}
        \vect{x}_1=\frac{1}{\sqrt{1+\lVert\vect{z}_*\rVert_2^2}}
            \begin{pmatrix}1\\\vect{z}_*\end{pmatrix},\qquad
        \vect{v}=\frac{1}{\sqrt{1+\lVert\vect{z}\rVert_2^2}}
            \begin{pmatrix}1\\\vect{z}\end{pmatrix},\\
        \vect{e}=\vect{z}-\vect{z}_*,\qquad
        \vect{\xi}=\frac{\vect{e}}{\eps}.
    \end{gathered}
    \label{eq:projective-coordinates}
\end{equation}
Here $\vect{\xi}=\vect{\xi}(\eps)$ denotes the scaled projective error
of the input iterate.
By \Cref{lem:ground-state-iterate-expansions} in
\Cref{app:local-projective-expansions}
(specifically \eqref{eq:appendix-projective-orders}--\eqref{eq:appendix-residual-blocks}),
we have $\vect{z},\vect{z}_*,\vect{e}=\mathcal O(\eps)$,
$\vect{\xi}=\mathcal O(1)$, $\mu=d_1-E_0=\mathcal O(\eps^2)$,
$\alpha=v_1=1+\mathcal O(\eps^2)$, and $\vect{r}=\mathcal O(\eps)$.

By \eqref{eq:appendix-iterate-error}
(\Cref{lem:ground-state-iterate-expansions}) and
\eqref{eq:appendix-correction-leading-order}
(\Cref{lem:projected-correction-expansion}),
\begin{equation}
    \vect{v}-\vect{x}_1
    =\eps\begin{pmatrix}0\\\vect{\xi}\end{pmatrix}
     +\mathcal O(\eps^2),\qquad
    \vect{t}=-\eps\begin{pmatrix}0\\\vect{\xi}\end{pmatrix}
     +\mathcal O(\eps^2),
    \label{eq:leading-vector-cancellation}
\end{equation}
which immediately proves \eqref{eq:t-cancels-vector-error}.

Now set $\vect{h}=\vect{v}+\vect{t}-\vect{x}_1=\mathcal O(\eps^2)$.
Because $H$ is symmetric and $(H-\lambda_1I)\vect{x}_1=0$,
\[
    E_{\mathrm{vec}}-\lambda_1
    =\frac{\vect{h}^{\mathsf T}(H-\lambda_1I)\vect{h}}
    {\lVert\vect{x}_1+\vect{h}\rVert_2^2}
    =\mathcal O(\eps^4).
\]
From the block structure \eqref{eq:H-block-graph} and
\eqref{eq:leading-vector-cancellation}
(with $t_1=\mathcal O(\eps^2)$ from \eqref{eq:appendix-t1-order}),
\[
    \vect{t}^{\mathsf T}(H-D)\vect{t}
    =2\eps t_1\vect{b}^{\mathsf T}\tilde{\vect{t}}
     +\eps\tilde{\vect{t}}^{\mathsf T}C\tilde{\vect{t}}
    =\eps^3\vect{\xi}^{\mathsf T}C\vect{\xi}+\mathcal O(\eps^4).
\]
Moreover, $\vect{r}=\mathcal O(\eps)$ and $\vect{t}=\mathcal O(\eps)$
imply $E_2^{\mathrm{int}}=-\vect{r}^{\mathsf T}\vect{t}=\mathcal O(\eps^2)$
and $E_2^{\mathrm{int}}\lVert\vect{t}\rVert_2^2=\mathcal O(\eps^4)$.
Substituting these estimates into \eqref{eq:exact-PE-Rayleigh-identity} yields
\begin{equation}
    E_{\mathrm{PE}}-\lambda_1
    =-\eps^3\vect{\xi}^{\mathsf T}C\vect{\xi}+\mathcal O(\eps^4),
    \label{eq:PE-main-expansion}
\end{equation}
completing the proof of \eqref{eq:corrected-vector-Rayleigh-error}.
\end{proof}

\Cref{lem:ground-state-iterate-expansions} gives
\begin{equation}
    E_0-\lambda_1
    =\eps^2\vect{\xi}^{\mathsf T}G\vect{\xi}
    +\eps^3\vect{\xi}^{\mathsf T}C\vect{\xi}+\mathcal{O}(\eps^4).
    \label{eq:E0-error-expansion}
\end{equation}
Together with \eqref{eq:PE-main-expansion}, this shows that the
scalar correction cancels the second-order term.
If, in addition, $\vect{\xi}^{\mathsf T}G\vect{\xi}\ge c>0$ for all
sufficiently small $\eps>0$, where $c$ is independent of $\eps$,
the relative energy error satisfies
\[
    \frac{|E_{\mathrm{PE}}-\lambda_1|}{E_0-\lambda_1}
    =\mathcal{O}(\eps).
\]

\begin{remark}[Nonvariational postprocessed energy]
\label{rem:nonvariational-energy}
The cubic term in \eqref{eq:PE-main-expansion} has no fixed sign.
Thus $E_{\mathrm{PE}}$ is not a variational estimate and should be
assessed by its absolute error rather than by its position
relative to $\lambda_1$.
\end{remark}

\subsection{Cost--Accuracy Comparison}
\label{sec:cost-accuracy}

With one additional Hamiltonian application $H\vect{t}$, we can evaluate
\begin{equation}
    \begin{aligned}
        E_{\mathrm{vec}}
        &=
        E_0+
        \frac{E_2^{\mathrm{int}}+\vect{t}^{\mathsf T}(H-D)\vect{t}}
        {1+\lVert \vect{t}\rVert^2}\\
        &=R(\vect{v}+\vect{t}).
    \end{aligned}
    \label{eq:Evec-evaluation}
\end{equation}
\Cref{tab:cost-accuracy} compares the additional work
and energy errors for the three estimates.

For $n\geq3$, the data $(\vect{v},E_0,\vect{r},D)$ alone
cannot guarantee fourth-order accuracy over the matrix family
\eqref{eq:nearly-diagonal-H}. To see this, take
$\vect{v}=\vect{e}_1$.
Then $E_0=d_1$ and
\[
    \vect{r}=-\eps\begin{pmatrix}0\\\vect{b}\end{pmatrix},
    \qquad
    \vect{t}=-\eps\begin{pmatrix}0\\\vect{g}\end{pmatrix},
    \qquad \vect{g}=G^{-1}\vect{b}.
\]
Keep $D$ and $\vect{b}$ fixed while replacing $C$ by
$C+\Delta C$, where $\Delta C$ is symmetric with zero diagonal.
The data $(\vect{v},\vect{r},D)$ and $E_0$ remain unchanged, whereas
\eqref{eq:lambda-expansion} gives
\[
    \Delta\lambda_1
    =\eps^3\vect{g}^{\mathsf T}\Delta C\vect{g}+\mathcal{O}(\eps^4).
\]
If $\vect{g}$ has at least two nonzero components, $\Delta C$
can be chosen so that $\vect{g}^{\mathsf T}\Delta C\vect{g}\neq0$.
For such a pair of matrices, the estimator receives identical
input data but the ground-state energies differ by
$\Theta(\eps^3)$. By the triangle inequality, at least one of
the two absolute estimation errors is no smaller than half
this difference. Thus fourth-order accuracy cannot be
guaranteed using these data alone for this matrix family.
In this sense, the third-order accuracy of the scalar Olsen
correction is optimal within the specified information model.

\subsection{Inexact Hamiltonian Action}

Inexact matrix--vector products arise in iterative solvers when the
Hamiltonian action is approximated for efficiency
~\cite{SimonciniSzyld2003}.
When the Hamiltonian action is maintained only approximately,
the correction is evaluated using an inexact residual.
Let $\widetilde{\vect{r}}=\vect{r}+\delta\vect{r}$ denote the
residual after orthogonal projection, so that
$\delta\vect{r}\perp\vect{v}$.
Assume that $E_0$ is exact and that the operator
\[
    K=\left.Q(D-E_0I)Q\right|_{\vect{v}^{\perp}},
    \qquad Q=I-\vect{v}\vect{v}^{\mathsf T},
\]
is positive definite on $\vect{v}^{\perp}$.
The exact and inexact energy corrections are
$E_2^{\mathrm{int}}=-\vect{r}^{\mathsf T}K^{-1}\vect{r}$
and $\widetilde{E}_2^{\mathrm{int}}
=-\widetilde{\vect{r}}^{\mathsf T}K^{-1}\widetilde{\vect{r}}$,
respectively. Their difference is
\[
    \widetilde{E}_2^{\mathrm{int}}-E_2^{\mathrm{int}}
    =-2\vect{r}^{\mathsf T}K^{-1}\delta\vect{r}
     -\delta\vect{r}^{\mathsf T}K^{-1}\delta\vect{r}.
\]
Hence
\[
    |\widetilde{E}_2^{\mathrm{int}}-E_2^{\mathrm{int}}|
    \leq
    \frac{2\|\vect{r}\|\|\delta\vect{r}\|+\|\delta\vect{r}\|^2}
         {\lambda_{\min}(K)}.
\]
Under the assumptions of \Cref{thm:PE-superconvergence},
$\|\vect{r}\|=\mathcal{O}(\eps)$ and $\lambda_{\min}(K)$
is bounded away from zero: the reduced matrix approaches $G\succ0$
and the pivot parametrization is uniformly well conditioned.
Consequently, a residual error of $\mathcal{O}(\eps^2)$
is sufficient to preserve the $\mathcal{O}(\eps^3)$ accuracy
of the scalar energy estimate.

\subsection{Local Spectral Interpretation}
\label{sec:modal-interpretation}

We now fix $H$ and study the correction as the iterate approaches
the normalized ground-state eigenvector $\vect{x}_1$.
Let the columns of $U$ form an orthonormal basis of
$\vect{x}_1^\perp$, and define
\begin{equation}
    A=U^{\mathsf T}(H-\lambda_1I)U,\qquad
    M_*=U^{\mathsf T}(D-\lambda_1I)U.
\end{equation}
The simplicity of $\lambda_1$ implies $A\succ0$.
Also, $D_{ii}\geq\lambda_1$ by the Rayleigh--Ritz principle.
Equality is possible only if the corresponding coordinate vector
is a ground-state eigenvector. Thus the null space of
$D-\lambda_1 I$ is contained in $\operatorname{span}\{\vect{x}_1\}$,
and $M_*\succ0$.
Let $\{\vect{q}_j\}$ be a generalized eigenbasis satisfying
$A\vect{q}_j=\mu_jM_*\vect{q}_j$ and
$\vect{q}_i^{\mathsf T}M_*\vect{q}_j=\delta_{ij}$.
After sign alignment, write a nearby normalized state as
$\vect{v}=\sqrt{1-\|\vect{e}\|^2}\,\vect{x}_1+U\vect{e}$,
where $\vect{e}=\sum_j a_j\vect{q}_j$. Then
\begin{align}
\label{eq:modal-errors-1}
 E_0-\lambda_1&=\sum_j\mu_j a_j^2,\\
\label{eq:modal-errors-2}
 E_{\mathrm{PE}}-\lambda_1
   &=\sum_j\mu_j(1-\mu_j)a_j^2+\mathcal O(\|\vect{e}\|^3),\\
 E_{\mathrm{vec}}-\lambda_1
   &=\sum_j\mu_j(1-\mu_j)^2a_j^2+\mathcal O(\|\vect{e}\|^3).
\end{align}
To derive these expressions, first note that
$E_0-\lambda_1=\vect{e}^{\mathsf T}A\vect{e}$ and
\[
    \vect{r}=-UA\vect{e}+\mathcal{O}(\|\vect{e}\|^2).
\]
To expand both corrected energies, we first determine the wave-function
correction $\vect{t}$ to first order in $\vect{e}$.
Since $\vect{v}^{\mathsf T}\vect{t}=0$, the correction equation
\eqref{eq:internal_diag} can be written as
\[
    B(\vect{v})\vect{t}=\vect{r},\qquad
    B(\vect{v})=Q(D-E_0I)Q+\vect{v}\vect{v}^{\mathsf T}.
\]
At $\vect{v}=\vect{x}_1$, we have
$B(\vect{x}_1)=UM_*U^{\mathsf T}+\vect{x}_1\vect{x}_1^{\mathsf T}$.
Since $M_*\succ0$, the inverse $B(\vect{v})^{-1}$ varies smoothly
near $\vect{x}_1$ and satisfies $B(\vect{x}_1)^{-1}U=UM_*^{-1}$.
Combining this identity with the residual expansion gives
\[
    \vect{t}=B(\vect{v})^{-1}\vect{r}
             =-UM_*^{-1}A\vect{e}
             +\mathcal{O}(\|\vect{e}\|^2).
\]
Substituting these expansions into
$E_{\mathrm{PE}}=E_0-\vect{r}^{\mathsf T}\vect{t}$ and
$E_{\mathrm{vec}}=R(\vect{v}+\vect{t})$ yields
\[
    \begin{aligned}
        E_{\mathrm{PE}}-\lambda_1
        &=\vect{e}^{\mathsf T}A\vect{e}
          -\vect{e}^{\mathsf T}AM_*^{-1}A\vect{e}
          +\mathcal{O}(\|\vect{e}\|^3),\\
        E_{\mathrm{vec}}-\lambda_1
        &=\vect{e}_{\mathrm{c}}^{\mathsf T}A\vect{e}_{\mathrm{c}}
          +\mathcal{O}(\|\vect{e}\|^3),
    \end{aligned}
\]
where $\vect{e}_{\mathrm{c}}=(I-M_*^{-1}A)\vect{e}$.
Expanding in the generalized eigenbasis gives the stated formulas.

At quadratic order, the scalar correction undercorrects modes
with $0<\mu_j<1$ and overcorrects those with $\mu_j>1$.
Both corrections reduce the absolute quadratic energy error of
an individual mode when $0<\mu_j<2$, with exact cancellation
of the quadratic term at $\mu_j=1$.
The total scalar error depends on the distribution of the
current error among these modes.
Unlike \Cref{thm:PE-superconvergence}, this analysis
holds for a fixed Hamiltonian and describes the coefficients
of the quadratic energy errors rather than their orders
in $\eps$.

\subsection{Average Modal Correction}

These observations can be understood in terms of the local
spectral analysis in \Cref{sec:modal-interpretation}.
For a nonzero error vector $e=\sum_j a_j q_j$, define
\[
    \bar{\mu}(e)
    =\frac{\sum_j\mu_j^2a_j^2}
          {\sum_j\mu_ja_j^2}.
\]
It follows from \Cref{eq:modal-errors-1} and \Cref{eq:modal-errors-2} that
\begin{equation}
    \frac{E_{\rm PE}-\lambda_1}{E_0-\lambda_1}
    =1-\bar{\mu}(e)+O(\|e\|).
\end{equation}
Thus, to leading order, the scalar correction underestimates
the energy error when $\bar{\mu}(e)<1$ and overestimates
it when $\bar{\mu}(e)>1$.
In particular, it reduces the absolute energy error when
$0<\bar{\mu}(e)<2$, even if the corrected energy lies below
the ground-state energy.

Since $\bar{\mu}(e)$ depends on the error direction,
different eigensolvers may exhibit different correction
behavior for the same Hamiltonian.

\clearpage
\section{Supporting Results for the Benzene Calculation}
\label[appendix]{app:benzene-results}

\begin{figure}[H]
  \centering
  \includegraphics[width=\linewidth,height=.72\textheight,keepaspectratio]
  {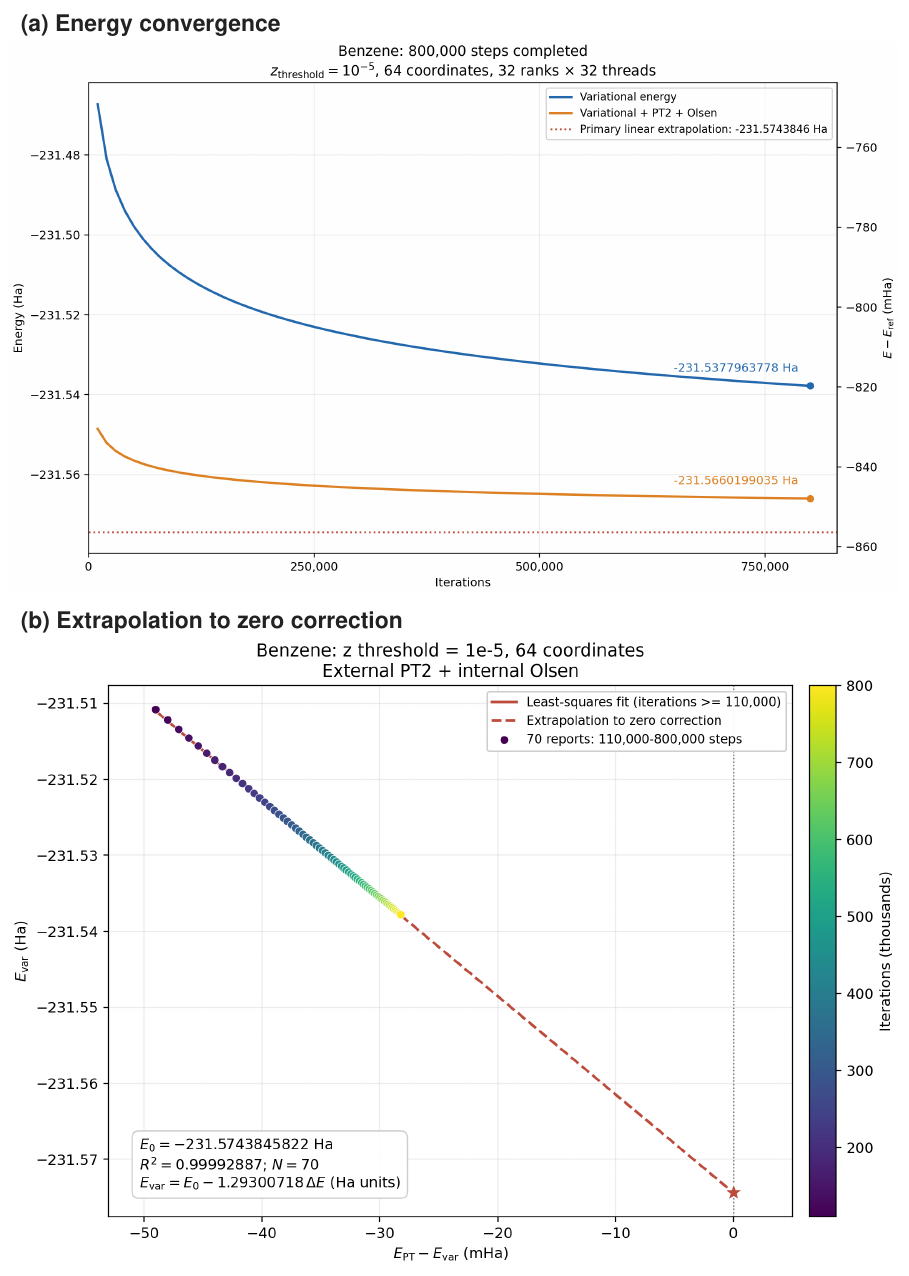}
  \caption{Energy convergence and extrapolation for the benzene
  IP-CDFCI calculation. (a) Variational and jointly corrected total
  energies versus block iteration. The right axis expresses the energy
  relative to the run's offset of approximately $-230.718079$~Ha.
  (b) Linear fit of the variational energy against the sum of both
  corrections. The label $E_0$ in the fit inset denotes the intercept
  at zero correction, called the extrapolated energy in the text.}
  \label{fig:benzene-convergence}
\end{figure}

\Cref{fig:benzene-convergence} shows the energy trajectory for the
$800{,}000$-block benzene calculation and the linear fit used to
estimate the zero-correction energy reported in the main text.

\section{Technical Proofs}
\label[appendix]{app:technical-proofs}

\subsection{Characterization of the Projected Diagonal Assumption}
\label[appendix]{app:M-assumption}

Assume $n\geq2$ and order the determinants by diagonal energy so that
$d_1\leq d_2\leq\cdots\leq d_n$, with $M=D-E_0I$.

\begin{proposition}[Necessary and sufficient condition for \eqref{eq:M-assumption}]
\label{prop:M-assumption-characterization}
If $d_1<d_2$, then condition~\eqref{eq:M-assumption} holds if and only if either
\begin{equation}
    E_0<d_1,
    \label{eq:M-characterization-below-d1}
\end{equation}
or
\begin{equation}
    d_1\leq E_0<d_2
    \quad\text{and}\quad
    v_1^2+(d_1-E_0)\sum_{i=2}^n\frac{v_i^2}{d_i-E_0}>0.
    \label{eq:M-characterization-gap}
\end{equation}
If $d_1=d_2$, then \eqref{eq:M-assumption} holds if and only if $E_0<d_1$.
\end{proposition}

\begin{proof}
If $E_0<d_1$, then $M=D-E_0I\succ0$, so \eqref{eq:M-assumption} holds.
If $E_0\geq d_2$, then $\operatorname{span}\{\vect{e}_1,\vect{e}_2\}$
intersects $\vect{v}^{\perp}$ in a nonzero vector $\vect{x}$ satisfying
$\vect{x}^{\mathsf T}M\vect{x}
=(d_1-E_0)x_1^2+(d_2-E_0)x_2^2\leq0$, violating
\eqref{eq:M-assumption}. This also completes the case $d_1=d_2$.

Now suppose $d_1<d_2$ and $d_1\leq E_0<d_2$.
If $v_1=0$, then $\vect{e}_1\in\vect{v}^{\perp}$ and
$\vect{e}_1^{\mathsf T}M\vect{e}_1=d_1-E_0\leq0$, violating
\eqref{eq:M-assumption}. Thus $v_1\neq0$ is necessary.
Taking $p=1$ in \eqref{eq:pivot-block-partition}, we have
$\alpha=v_1\neq0$, $\mu=d_1-E_0\leq0$, and
$\tilde M=\operatorname{diag}(d_2-E_0,\ldots,d_n-E_0)\succ0$.
Every vector $\vect{x}\in\vect{v}^{\perp}$ is uniquely written as
$\vect{x}=(-\tilde{\vect{v}}^{\mathsf T}\tilde{\vect{x}}/\alpha,
\tilde{\vect{x}}^{\mathsf T})^{\mathsf T}$ with
$\tilde{\vect{x}}\in\mathbb R^{n-1}$, so
\[
    \vect{x}^{\mathsf T}M\vect{x}
    =\tilde{\vect{x}}^{\mathsf T}
    \left(\tilde M+\frac{\mu}{\alpha^2}
    \tilde{\vect{v}}\tilde{\vect{v}}^{\mathsf T}\right)\tilde{\vect{x}}.
\]
Congruence by $\tilde M^{-1/2}$ transforms the parenthesized matrix into
$I+(\mu/\alpha^2)(\tilde M^{-1/2}\tilde{\vect{v}})
(\tilde M^{-1/2}\tilde{\vect{v}})^{\mathsf T}$.
Since $\mu\leq0$, this rank-one perturbation of the identity is positive
definite if and only if
\[
    1+\frac{\mu}{\alpha^2}
    \tilde{\vect{v}}^{\mathsf T}\tilde M^{-1}\tilde{\vect{v}}>0.
\]
Multiplying by $\alpha^2=v_1^2>0$ yields
\eqref{eq:M-characterization-gap}.
\end{proof}

\subsection{Ground-State, Energy, and Residual Expansions}
\label[appendix]{app:local-projective-expansions}

\begin{lemma}[Ground-state and iterate expansions for nearly diagonal Hamiltonians]
\label{lem:ground-state-iterate-expansions}
Under the assumptions of \Cref{thm:PE-superconvergence} with sign alignment
$(\vect{x}_1)_1>0$ and $\vect{v}^{\mathsf T}\vect{x}_1>0$, let
$\vect{g}=G^{-1}\vect{b}$ and define projective coordinates
$\vect{z}_*,\vect{z},\vect{e}=\vect{z}-\vect{z}_*$, and
$\vect{\xi}=\vect{e}/\eps$ as in \eqref{eq:projective-coordinates}.
Then as $\eps\to0^+$:
\begin{enumerate}
\item The lowest eigenpair satisfies
\begin{align}
    \vect{z}_*
    &=-\eps\vect{g}+\eps^2G^{-1}C\vect{g}+\mathcal O(\eps^3),
    \label{eq:appendix-zplus-expansion}\\
    \lambda_1
    &=d_1-\eps^2\vect{b}^{\mathsf T}G^{-1}\vect{b}
      +\eps^3\vect{g}^{\mathsf T}C\vect{g}+\mathcal O(\eps^4).
    \label{eq:lambda-expansion}
\end{align}
\item The projective coordinates and pivots ($p=1$) satisfy
\begin{equation}
    \begin{gathered}
        \vect{z},\vect{z}_*,\vect{e}=\mathcal O(\eps),\qquad
        \vect{\xi}=\mathcal O(1),\\
        \alpha=v_1=1+\mathcal O(\eps^2),\qquad
        \mu=d_1-E_0=\mathcal O(\eps^2).
    \end{gathered}
    \label{eq:appendix-projective-orders}
\end{equation}
\item The iterate error, Rayleigh quotient error, and residual blocks satisfy
\begin{align}
    \vect{v}-\vect{x}_1
    &=\eps\begin{pmatrix}0\\\vect{\xi}\end{pmatrix}
      +\mathcal O(\eps^2),
    \label{eq:appendix-iterate-error}\\
    E_0-\lambda_1
    &=\eps^2\vect{\xi}^{\mathsf T}G\vect{\xi}
      +\eps^3\vect{\xi}^{\mathsf T}C\vect{\xi}+\mathcal O(\eps^4),
    \label{eq:appendix-E0-error}\\
    \tilde{\vect{r}}
    &=-\eps G\vect{\xi}-\eps^2C\vect{\xi}+\mathcal O(\eps^3),
    \qquad \rho=r_1=\mathcal O(\eps^2).
    \label{eq:appendix-residual-blocks}
\end{align}
\end{enumerate}
All remainder bounds are uniform for $\vect{\xi}$ in bounded sets.
\end{lemma}

\begin{proof}
Since $d_1$ is the simple lowest eigenvalue of $D$, the normalized
eigenvector $\vect{x}_1$ converges to $\vect{e}_1$ as $\eps\to0^+$
under the chosen sign convention. Thus $(\vect{x}_1)_1>0$ for all
sufficiently small $\eps>0$. We can therefore divide $\vect{x}_1$
by its first component to obtain, in the projective coordinates
of \eqref{eq:projective-coordinates},
\[
    \vect{y}_*:=\frac{\vect{x}_1}{(\vect{x}_1)_1}
    =\begin{pmatrix}1\\ \vect{z}_*\end{pmatrix}.
\]
With $H(\eps)$ in the block form \eqref{eq:H-block-graph}, the first
row of $H(\eps)\vect{y}_*=\lambda_1\vect{y}_*$ gives
\begin{equation}
    \lambda_1=d_1+\eps\vect{b}^{\mathsf T}\vect{z}_*.
    \label{eq:appendix-lambda-from-zplus}
\end{equation}
Substituting \eqref{eq:appendix-lambda-from-zplus} into the second block
row yields $\vect{F}(\vect{z}_*,\eps)=0$, where
\[
    \vect{F}(\vect{z},\eps)
    =G\vect{z}+\eps\vect{b}+\eps C\vect{z}
     -\eps(\vect{b}^{\mathsf T}\vect{z})\vect{z}.
\]
Because $\vect{F}(0,0)=0$ and $\partial_{\vect{z}}\vect{F}(0,0)=G\succ0$,
the analytic implicit function theorem produces a unique analytic branch
$\vect{z}_*(\eps)=\eps\vect{z}_1+\eps^2\vect{z}_2+\mathcal O(\eps^3)$
near $\eps=0$, corresponding to the lowest eigenpair by the spectral gap
at $\eps=0$. Matching powers of $\eps$ gives
$G\vect{z}_1+\vect{b}=0$ and $G\vect{z}_2+C\vect{z}_1=0$,
establishing \eqref{eq:appendix-zplus-expansion}; substituting into
\eqref{eq:appendix-lambda-from-zplus} proves \eqref{eq:lambda-expansion}.

From \eqref{eq:appendix-zplus-expansion},
$\vect{x}_1=\vect{e}_1+\mathcal O(\eps)$.
Combined with $\lVert\vect{v}-\vect{x}_1\rVert_2=\mathcal O(\eps)$,
this implies $\vect{v}=\vect{e}_1+\mathcal O(\eps)$, hence
$\vect{z}=\tilde{\vect{v}}/v_1=\mathcal O(\eps)$,
$\vect{e}=\vect{z}-\vect{z}_*=\mathcal O(\eps)$, and
$\vect{\xi}=\vect{e}/\eps=\mathcal O(1)$.
Writing $\vect{y}=(1,\vect{z}^{\mathsf T})^{\mathsf T}
=\vect{y}_*+(0,\vect{e}^{\mathsf T})^{\mathsf T}$ and using
$(H-\lambda_1I)\vect{y}_*=0$ gives
\[
    E_0-\lambda_1
    =\frac{\vect{y}^{\mathsf T}(H-\lambda_1I)\vect{y}}
    {1+\lVert\vect{z}\rVert_2^2}
    =\frac{\vect{e}^{\mathsf T}
    \bigl(G+\eps C+(d_1-\lambda_1)I\bigr)\vect{e}}
    {1+\lVert\vect{z}\rVert_2^2}.
\]
Substituting $\vect{e}=\eps\vect{\xi}$,
$d_1-\lambda_1=\mathcal O(\eps^2)$, and
$(1+\lVert\vect{z}\rVert_2^2)^{-1}=1+\mathcal O(\eps^2)$ yields
\eqref{eq:appendix-E0-error}, and combining
\eqref{eq:appendix-E0-error} with \eqref{eq:lambda-expansion} yields
$\mu=d_1-E_0=\mathcal O(\eps^2)$.

Next, $\vect{z}=\vect{z}_*+\eps\vect{\xi}
=\eps(\vect{\xi}-\vect{g})+\eps^2G^{-1}C\vect{g}+\mathcal O(\eps^3)$.
Expanding $(1+\lVert\vect{z}\rVert_2^2)^{-1/2}$ in
\eqref{eq:projective-coordinates} gives
\begin{align}
    \alpha=v_1
    &=1-\frac12\eps^2\lVert\vect{\xi}-\vect{g}\rVert_2^2
      +\mathcal O(\eps^3),
    \label{eq:appendix-v0-first}\\
    \tilde{\vect{v}}
    &=\eps(\vect{\xi}-\vect{g})+\eps^2G^{-1}C\vect{g}
      +\mathcal O(\eps^3).
    \label{eq:appendix-v0-perp}
\end{align}
Comparing \eqref{eq:appendix-v0-first}--\eqref{eq:appendix-v0-perp}
with the corresponding expansion of $\vect{x}_1$ (obtained by setting
$\vect{\xi}=0$) gives \eqref{eq:appendix-iterate-error} and completes
\eqref{eq:appendix-projective-orders}.
Finally, from \eqref{eq:H-block-graph}, the lower residual block is
\[
    \tilde{\vect{r}}
    =-\eps\vect{b}\alpha
     +\bigl((E_0-d_1)I-G-\eps C\bigr)\tilde{\vect{v}}.
\]
Substituting \eqref{eq:appendix-v0-first}--\eqref{eq:appendix-v0-perp},
$E_0-d_1=\mathcal O(\eps^2)$, and $G\vect{g}=\vect{b}$ cancels the
$\mathcal O(\eps)$ reference-coupling terms and yields
$\tilde{\vect{r}}=-\eps G\vect{\xi}-\eps^2C\vect{\xi}+\mathcal O(\eps^3)$.
Orthogonality $\vect{v}^{\mathsf T}\vect{r}=0$ gives
$\rho=r_1=-\tilde{\vect{v}}^{\mathsf T}\tilde{\vect{r}}/\alpha
=\mathcal O(\eps^2)$, proving \eqref{eq:appendix-residual-blocks}.
\end{proof}

\subsection{Cancellation of the Leading Eigenvector Error}
\label[appendix]{app:SM-reduction}

\begin{lemma}[Asymptotic expansion of the projected diagonal correction]
\label{lem:projected-correction-expansion}
Under the hypotheses and notation of \Cref{lem:ground-state-iterate-expansions},
for sufficiently small $\eps>0$ the unique solution
$\vect{t}=(t_1,\tilde{\vect{t}}^{\mathsf T})^{\mathsf T}$
of \eqref{eq:internal_diag} satisfies
\begin{align}
    \tilde{\vect{t}}
    &=-\eps\vect{\xi}-\eps^2G^{-1}C\vect{\xi}+\mathcal O(\eps^3),
    \label{eq:appendix-tperp-expansion}\\
    t_1&=-\frac{\tilde{\vect{v}}^{\mathsf T}\tilde{\vect{t}}}{\alpha}
      =\mathcal O(\eps^2),
    \label{eq:appendix-t1-order}
\end{align}
and hence
\begin{equation}
    \vect{t}=-\eps\begin{pmatrix}0\\\vect{\xi}\end{pmatrix}
      +\mathcal O(\eps^2).
    \label{eq:appendix-correction-leading-order}
\end{equation}
\end{lemma}

\begin{proof}
Take pivot $p=1$ in \eqref{eq:pivot-block-partition}, so that
$\alpha=v_1$, $\rho=r_1$, $\mu=d_1-E_0$, $c=\mu/\alpha^2$,
$\tilde M=G+\mu I$, and
$\vect{q}=\tilde{\vect{r}}-(\rho/\alpha)\tilde{\vect{v}}$.
By \Cref{lem:ground-state-iterate-expansions}
(\eqref{eq:appendix-projective-orders}, \eqref{eq:appendix-residual-blocks},
and \eqref{eq:appendix-v0-perp}), we have
\[
    \alpha=1+\mathcal O(\eps^2),\qquad
    \mu=\mathcal O(\eps^2),\qquad
    c=\mathcal O(\eps^2),\qquad
    \tilde M^{-1}=G^{-1}+\mathcal O(\eps^2),
\]
and $\vect{q}=\tilde{\vect{r}}+\mathcal O(\eps^3)=\mathcal O(\eps)$
while $\tilde{\vect{v}}=\mathcal O(\eps)$.
Substituting these orders into the Sherman--Morrison formula
\eqref{eq:SM-reduced-solution},
\[
    \tilde{\vect{t}}
    =\tilde M^{-1}\vect{q}
    -\frac{c\tilde M^{-1}\tilde{\vect{v}}
        \tilde{\vect{v}}^{\mathsf T}\tilde M^{-1}\vect{q}}
    {1+c\tilde{\vect{v}}^{\mathsf T}\tilde M^{-1}\tilde{\vect{v}}},
\]
shows that the denominator is $1+\mathcal O(\eps^4)$ and the rank-one
update term is $\mathcal O(\eps^5)$.
Substituting $\tilde M^{-1}=G^{-1}+\mathcal O(\eps^2)$ and
$\vect{q}=-\eps G\vect{\xi}-\eps^2C\vect{\xi}+\mathcal O(\eps^3)$
yields \eqref{eq:appendix-tperp-expansion}.
Equation~\eqref{eq:appendix-t1-order} follows immediately from
\eqref{eq:pivot-correction-parametrization} because
$\tilde{\vect{v}}=\mathcal O(\eps)$ and
$\tilde{\vect{t}}=\mathcal O(\eps)$, and combining
\eqref{eq:appendix-tperp-expansion}--\eqref{eq:appendix-t1-order}
establishes \eqref{eq:appendix-correction-leading-order}.
\end{proof}

\printbibliography

\end{document}